\documentclass{aa}  
\usepackage{graphicx}
\usepackage{txfonts}
\usepackage{multirow}
\usepackage{lipsum}
\newcommand{\saysay}[1]{``#1''}
\def\txs{TXS 0506$+$056}
\def\athena{ATHE$\nu$A}
\newcommand{\ICSearch}{\hyperlink{cite.abbasi_search_2025}{\textit{IC-P1}}}
\newcommand{\ICSearchCorona}{\hyperlink{cite.abbasi_icecube_2025}{\textit{IC-P2}}}
\newcommand{\ICEvidence}{\hyperlink{cite.abbasi_evidence_2026a}{\textit{IC-P3}}}

\def\ngc{NGC 1068}
\def\gray{$\gamma$-ray}

\usepackage{subcaption}
\usepackage{lscape}
\usepackage{placeins}
\usepackage{hyperref}
\usepackage{cleveref} \Crefname{section}{Sect.}{Sects.}   \Crefname{figure}{Fig.}{Figs.}   \Crefname{equation}{Eq.}{Eqs.}
\usepackage{xcolor}

\begin{document}
	\title{Neutrinos from magnetized Seyfert coronae: Probing magnetic reconnection with IceCube}
	
	\author{Jose Maria Sanchez Zaballa\inst{1,2}\corrauth{jose.sanchez@desy.de}   
		\and Despina Karavola\inst{3}
		\and Alessandra Azzollini\inst{1}
		\and Damiano Fiorillo\inst{4}
		\and Maria Petropoulou\inst{3}
		\and Georgios Vasilopoulos\inst{3}
		\and Annette Bremer\inst{2}
		\and Sara Buson\inst{1,2}
	}
	
	\institute{Deutsches Elektronen-Synchrotron DESY, Platanenallee 6, 15738 Zeuthen, Germany
		\and  Julius-Maximilians-Universit{\"a}t W{\"u}rzburg, Fakult{\"a}t f{\"u}r Physik und Astronomie, Institut f{\"u}r Theoretische Physik und Astrophysik, Lehrstuhl f{\"u}r Astronomie, Emil-Fischer-Stra{\ss}e 31, 97074 W{\"u}rzburg, Germany
		\and National and Kapodistrian University of Athens, University Campus Zografos, GR 15784, Athens, Greece
		\and Gran Sasso Science Institute (GSSI), I-67100 L'Aquila, Italy
	}
	
	\date{Received \today}
	
	\abstract
	{The compelling evidence of TeV neutrinos from the Seyfert galaxy \ngc{}, observed without accompanying TeV \gray{}s, supports its corona as the most likely production site. Although searches for similar sources found hints of additional emitters, the underlying production mechanism remains unresolved.}
	{Among the proposed coronal scenarios, we explore reconnection in magnetospheric current sheets by comparing theoretical predictions with 10 years of public IceCube data on Seyfert galaxies. By considering both neutrino excesses and non-detections, we aim to constrain the proton plasma magnetization $\sigma_p$.}
	{From the BAT AGN Spectroscopic Survey, we select the 20\% brightest X-ray Seyfert galaxies in the northern-sky. We compute their neutrino spectra from the properties of each galaxy for a range of $\sigma_p$ values, accounting for synchrotron losses of pions and muons, and convolve them with the IceCube detector response. We then assess their detectability using an unbinned maximum-likelihood analysis, and compare our predictions with the unblinded data.}
	{Five sources are associated with a neutrino excess, but a binomial test shows no collective excess. Simulations exclude $\sigma_p \gtrsim 10^5$ as a value common to the whole sample, allowing at most ${\sim}15\%$ of the sources to reach such magnetizations, whereas $\sigma_p \leq 10^{4}$ cannot be excluded at 95\% confidence level. 
		For \ngc{}, we find good agreement with the best-fit neutrino spectrum for a model with a bright X-ray corona and a steep proton distribution, constraining the magnetization parameter to $10^3 \lesssim \sigma_p \lesssim 10^4$;
		for NGC~4151, $\sigma_p = 10^6$ is already disfavored.}
	{Within the reconnection model, high-proton magnetization cannot be common among X-ray-bright Seyfert galaxies, and the low-magnetization regime, not excluded by the population, can also account for \ngc{}. This agrees with independent studies of the diffuse neutrino flux. Our candidates are natural targets for IceCube-Gen2, Baikal-GVD  and P-ONE, while a comparable southern-sky sample motivates follow-up with KM3NeT/ARCA.}
	
	
	\titlerunning{Probing magnetic reconnection with IceCube}
	\authorrunning{Sanchez Zaballa, J.M., et al.}
	\maketitle
	
	\section{Introduction}
	\label{sec:intro}
	Since the discovery of an astrophysical high-energy (TeV--PeV) neutrino flux by the IceCube Neutrino Observatory \citep{icecube_collaboration_evidence_2013}, 
	identifying the populations of astrophysical sources that originate it represents
	one of the main open questions in neutrino astronomy \citep[for a review, see][]{kurahashi_highenergy_2022}. 
	Active galactic nuclei (AGN) represent a particularly promising source class and have long been viewed as promising candidates \citep[e.g.,][]{stecker_highenergy_1991, waxman_high_1998, murase_highenergy_2023}, since they are powerful emitters of non-thermal, high-energy electromagnetic radiation \citep{takahara_electron-positron_1985} and are among the most energetic and luminous objects in the Universe \citep{marconi_local_2004, ghisellini_radiative_2013, padovani_active_2017}. Powered by supermassive black holes (SMBH) actively accreting matter, these cores generally outshine their host galaxies \citep{lynden-bell_galactic_1969, rees_black_1984}. In addition, in some cases, a pair of relativistic jets can be generated, producing radiation across the full electromagnetic spectrum \citep{blandford_relativistic_2019}.
	
	In recent years, a first major milestone was achieved when the spatial and temporal association between the \gray{} flare from the blazar \txs{} (with its jet pointing toward Earth) and the high-energy neutrino IC-170922A was proposed \citep{icecube_collaboration_neutrino_2018, padovani_dissecting_2018, garrappa_investigation_2019, reimer_cascading_2019}. Although there is tension between different models explaining this emission at the time of the neutrino arrival \citep[for instance][among others]{keivani_multimessenger_2018, cerruti_leptohadronic_2019, petropoulou_multiepoch_2020}, this finding supported the previously suggested association of blazars as neutrino sources \citep[][see also \citealp{buson_beginning_2022, buson_erratum_2022, buson_extragalactic_2023, bellenghi_correlating_2023, abbasi_search_2026}]{mannheim_proton_1993, padovani_simplified_2015, aartsen_contribution_2017}. 
	Systematic multiwavelength follow-ups of neutrino alerts and of candidate neutrino blazars have since been carried out \citep{franckowiak_patterns_2020, garrappa_fermilat_2024}, and studies of blazars proposed as neutrino counterparts, both as a population and individually, have explored their physical properties, lepto-hadronic emission, and X-ray spectral signatures, finding that their neutrino output can be within reach of IceCube \citep{fichetdeclairfontaine_hadronic_2023, azzollini_physical_2025, sanchezzaballa_xray_2025, pfeiffer_leptohadronic_2026, boughelilba_leptohadronic_2026}.
	Likewise, the ultra-high-energy event KM3-230213A detected by KM3NeT \citep{aiello_observation_2025} has motivated a multiwavelength characterization of its candidate blazar counterparts \citep{adriani_characterizing_2026}.
	
	More recently, the IceCube Collaboration reported a time-integrated TeV neutrino excess consistent with the direction of \ngc{}, an obscured Seyfert galaxy, a different AGN subclass \citep{icecube_collaboration_evidence_2022}. Unlike blazars, Seyfert galaxies do not host powerful relativistic jets, and the bulk of their nuclear electromagnetic output is thought to originate in the vicinity of the SMBH. The neutrino flux inferred for \ngc{} exceeds the \gray{} flux measured at GeV energies \citep{ackermann_gev_2012} and the upper limits at TeV energies \citep{acciari_constraints_2019}. This has been interpreted as an indication that the neutrinos are produced in a compact, \gray{}-opaque region, such as the SMBH corona \citep{murase_hidden_2020, inoue_origin_2020, padovani_highenergy_2024, neronov_neutrino_2024}. In AGN, the \saysay{corona} denotes a compact region located close to the SMBH that powers the non-thermal X-rays observed from the vast majority of non-jetted sources. Although its precise geometry and physical properties remain model-dependent \citep[for a review, see][and references therein]{cackett_reverberation_2021}, the corona typically extends over a few to several tens of Schwarzschild radii \citep{reis_size_2013, fabian_properties_2015} and is permeated by a dense X-ray field. This field is generally attributed to the Comptonization of optical--UV accretion-disk photons of energetic electrons \citep{haardt_two-phase_1991, merloni_accretion_2001, wilkins_comptonization_2015}. 
	
	In general, the recipe for neutrino production consists of a cosmic ray acceleration site, plus a high-density target of photons or protons to produce pions. Naturally, the corona acts as a target for proton--photon ($p\gamma$) interactions that generate neutrinos \citep{berezinsky_high-energy_1981}, although some models suggest that $pp$ interactions may also occur in this region \citep{murase_hidden_2020}. In addition, the corona absorbs high-energy \gray{}s, providing the opacity needed to prevent TeV emission from escaping, as observed in \ngc{} \citep{inoue_highenergy_2019, murase_hidden_2020}. The corona is therefore a compelling site for neutrino production, provided that protons can be accelerated to sufficiently high energies. Several mechanisms have been proposed to this end, including diffusive shock acceleration \citep{inoue_origin_2020}, stochastic gyroresonant acceleration \citep{murase_hidden_2020, kheirandish_high-energy_2021}, nonresonant acceleration in strongly magnetized turbulence \citep{fiorillo_magnetized_2024, lemoine_neutrinos_2025, saurenhaus_constraining_2026}, a two-step scenario combining preacceleration by reconnection with subsequent reacceleration in turbulence \citep{mbarek_interplay_2024}, and a magnetic reconnection scenario \citep{fiorillo_tev_2024, karavola_neutrino_2025}.
	
	Alongside neutrino searches focused on \gray{}-loud AGN, a parallel, complementary program has emerged to test non-jetted AGN as potential neutrino sources, motivated by the \ngc{} detection \citep[e.g.,][among others]{neronov_neutrino_2024, padovani_highenergy_2024}. Recent IceCube studies of X-ray-bright non-jetted AGN report growing evidence that their cores produce neutrinos, with a small set of candidates beyond \ngc{}, including NGC 4151, CGCG 420-015, and NGC 7469, appearing as low-significance outliers \citep[][hereafter \ICSearch{}, \ICSearchCorona{}, \ICEvidence{} respectively]{abbasi_search_2025, abbasi_icecube_2025, abbasi_evidence_2026}. In particular, \ICSearchCorona{} tested a disk-corona model with stochastic-acceleration parameters tuned to reproduce the \ngc{} neutrino flux, applied uniformly across their source catalog. The absence of a significant stacking signal in that analysis suggests that the parameters required to explain \ngc{} are not shared by most sources in the sample, indicating that a single, \ngc{}-calibrated stochastic-acceleration model may not adequately describe the population as a whole.
	
	In a related analysis, \citet{karavola_diffuse_2026} applied the magnetic reconnection coronal framework to a synthetic AGN catalog spanning $z=0-4$ and constructed to match observed X-ray and mid-infrared populations. They showed that non-jetted AGN coronae can fully account for the IceCube diffuse flux up to $\sim 1$~PeV, provided that only a relatively small subset ($\sim 10\%$) of the sources exhibit a high proton magnetization $\sigma_p$ (the ratio of magnetic energy density to the rest-mass energy density of upstream protons, see \Cref{sec:model}), while the bulk of the population occupies lower magnetization values.
	Independently, interpreting the diffuse flux as dominated by a single source class with $p\gamma$ interactions on a thermal photon target favors target temperatures of ${\sim}100$~eV and kG-scale magnetic fields, pointing to AGN cores as a plausible origin \citep{winter_singlesourceclass_2026}. 
	These results motivate a source-resolved search for coronal neutrino emission, in which coronal parameters are varied over their plausible ranges rather than fixed to a single \ngc{}-based reference model \citep[e.g.,][]{testagrossa_neutrinos_2026, carpio_multimessenger_2026, saurenhaus_detectability_2026}. 
	In this direction, \citet{mukhopadhyay_hidden_2026} compiled a theory-guided sample of X-ray-bright, jet-quiet AGN selected by their intrinsic X-ray flux, and forecast their detection prospects with IceCube, IceCube-Gen2, and KM3NeT within a magnetically powered corona model.
	
	In this work, we extend the search for neutrino excesses beyond \ngc{} to a broader sample of Seyfert galaxies, considering the coronal reconnection model of \citet{karavola_neutrino_2025} convolved with the public instrument response functions (IRFs) of IceCube through \texttt{icecubepy}\footnote{\href{https://github.com/messmapp/icecubepy-public}{https://github.com/messmapp/icecubepy-public}}. In \Cref{sec:framework}, we describe the reconnection model and the neutrino data analysis, performed with \texttt{icecubepy}, and outline the criteria used to select the Seyfert galaxies that are the most informative targets for the model, based on their calorimetric neutrino luminosity. In \Cref{sec:methods}, we use the intrinsic properties of each source to predict its neutrino spectrum for each value of $\sigma_p$ and describe how we inject it into a simulation of the IceCube detector. In \Cref{sec:results}, we compare these predictions with the unblinded data. Building on the recovered sources, we compare their number with that expected under each value of $\sigma_p$ and constrain the fraction of sources that may exhibit each magnetization (\Cref{sec:counting}). Finally, we compare the best-fitting spectral parameters of the most prominent source in our sample with the values predicted by the model (\Cref{sec:kde}). We summarize our findings and conclusions in \Cref{sec:conclusion}.
	
	\section{Theoretical neutrino model and IceCube data framework}
	\label{sec:framework}
	\subsection{Coronal neutrino model from magnetic reconnection}
	\label{sec:model}
	In a reconnection-powered coronal model \citep{fiorillo_tev_2024, karavola_neutrino_2025}, neutrinos originate in a compact, highly magnetized zone near the SMBH, identified with a large-scale magnetic reconnection layer that forms in the black hole magnetosphere. We assume this region has a characteristic scale $R \lesssim 10\,r_g$, where $r_g = GM/c^2$ is the gravitational radius. A fraction $\eta_X$ of the dissipated magnetic energy is radiated as coronal X-rays, with a bolometric ($0.1$--$100$~keV) luminosity $L_X = \eta_X\, c\, \beta_\mathrm{rec}\, B^2 R^2$, so that the reconnecting field strength is set by the observed X-ray luminosity,
	\begin{equation}
		B = \left( \frac{L_X}{\eta_X\, c\, \beta_\mathrm{rec}\, R^2} \right)^{1/2},
		\label{eq:B}
	\end{equation}
	where $\beta_\mathrm{rec}$ is the reconnection rate in units of $c$. The X-ray field, which serves as the target for photohadronic interactions and may act as the source of \gray{} opacity, is modeled as a power law with photon index $s_X= 2$ between $0.1$ and $100$~keV.
	
	Similarly, a fraction $\eta_p$ of the dissipated magnetic energy is transferred to relativistic protons, with luminosity
	\begin{equation}
		L_p = \frac{\eta_p}{\eta_X}\, L_X.
		\label{eq:Lp}
	\end{equation}
	In \cite{karavola_diffuse_2026}, a value of $\eta_p/\eta_X = 0.2$ was assumed based on particle-in-cell simulations indicating that this ratio is mostly insensitive to the guide-field strength, but varies with the pair loading of the plasma, spanning $\sim0.1$ in pair-dominated conditions up to $\sim1$ in electron--proton plasmas (\citealp{petropoulou_relativistic_2019}; see also \citealp{mancini_energy_2026}). In the model, it is assumed that protons are accelerated in the reconnection layer to a broken power-law distribution, $dN_p/d\gamma_p \propto \gamma_p^{-1}$ up to a break at $\gamma_\mathrm{p,br}$ \citep{guo_efficient_2016} and $\gamma_p^{-s_p}$ above it. The break Lorentz factor is determined as $\gamma_\mathrm{p,br} \sim \sigma_p = B^2/(4\pi n_p m_p c^2)$ where $n_p$ is the density of non-relativistic protons in the upstream region \citep[see][]{karavola_diffuse_2026, comisso_concurrent_2024}. Because $\sigma_p$ fixes the proton break energy, it directly controls the peak energy of the neutrino spectrum. The post-break slope $s_p$ depends on the strength of the reconnection guide field. For this work, we consider as our fiducial model $s_p = 3$, which corresponds to strong guide-field reconnection \citep{comisso_concurrent_2024}. 
	
	Under these assumptions, the neutrino output is governed mainly by two parameters \citep{karavola_neutrino_2025}: the proton magnetization $\sigma_p$ and the X-ray Eddington ratio $\lambda_{X,\mathrm{Edd}} = L_X/L_\mathrm{Edd}$. The latter sets the photomeson production efficiency, i.e., the fraction of the proton energy transferred to secondaries, through the coronal photon compactness $\ell_X \propto L_X/R$, which for $R \propto r_g$ scales as $\lambda_{X,\mathrm{Edd}}$. Below a critical Eddington ratio $\lambda_\mathrm{Edd,crit} \propto \sigma_p^{-1}$, the corona is optically thin to $p\gamma$ interactions, and the fraction of the coronal luminosity converted into neutrinos grows linearly with $\lambda_{X,\mathrm{Edd}}$. Above $\lambda_\mathrm{Edd,crit}$, the corona becomes optically thick to $p\gamma$ interactions and reaches a calorimetric regime, in which essentially all the proton energy is deposited in secondaries and this fraction saturates. In this regime, the all-flavor neutrino luminosity reaches its maximum,
	\begin{equation}
		L_\nu^\mathrm{max} \simeq \frac{3}{8}\,L_p = \frac{3}{8}\,\frac{\eta_p}{\eta_X}\,L_X,
		\label{eq:Lnu_max}
	\end{equation}
	where the factor $3/8$ accounts for the fraction of the proton energy lost in $p\gamma$ interactions that ends up in neutrinos.
	
	\subsection{Sample}
	\label{sec:sample}
	\begin{figure}
		\centering
		\includegraphics[width=\linewidth]{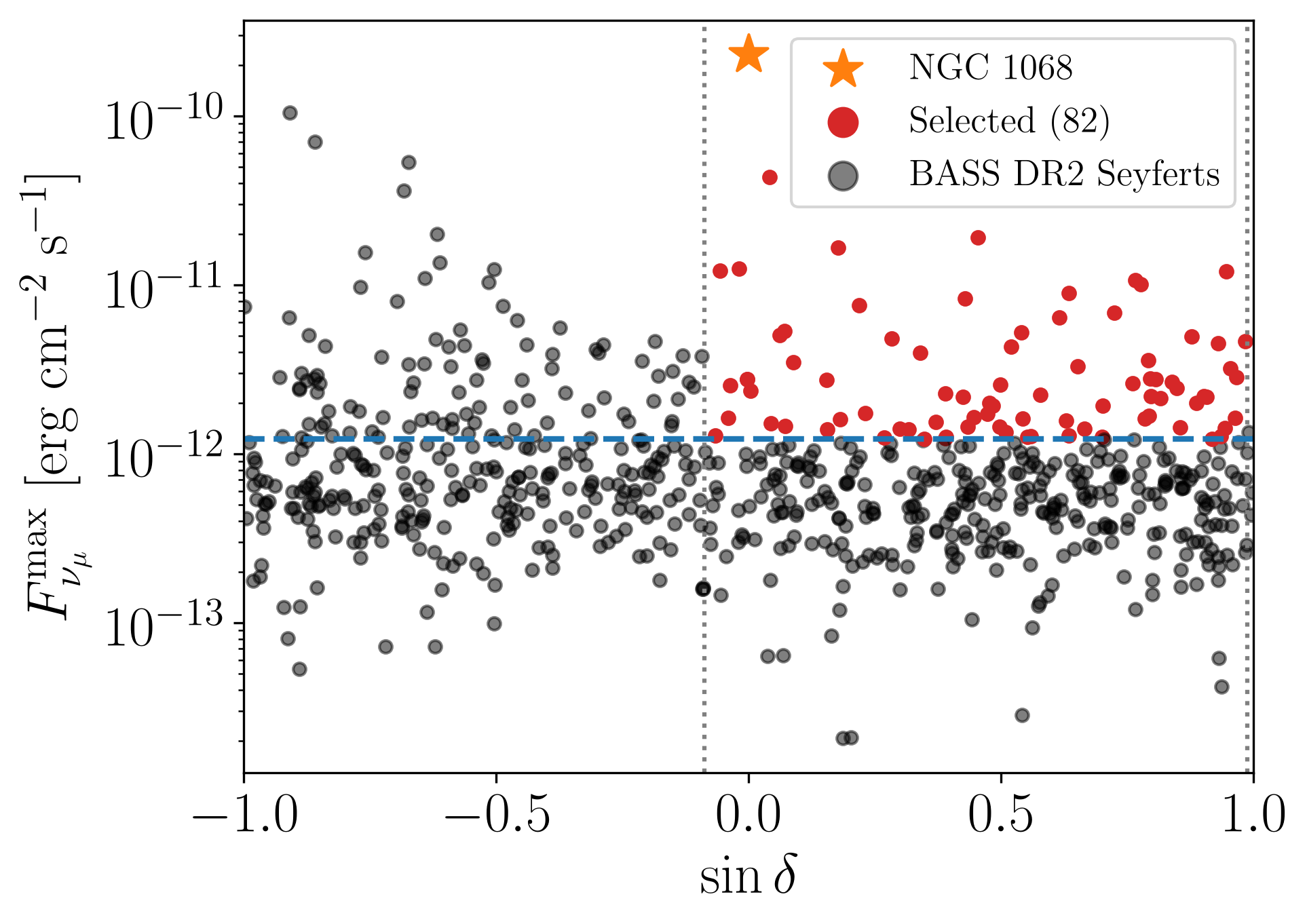}
		\caption{Maximum neutrino flux predicted by the magnetic reconnection model in the calorimetric limit for the BASS DR2 Seyfert galaxies, as a function of declination. Red points mark the 82 selected sources, i.e., those above the flux threshold (dashed line) within $-5\degr < \delta < 81\degr$ (dotted lines). These are listed in \Cref{tab:sample}. The star marks \ngc{}, shown for reference but excluded from the sample.}
		\label{fig:sample-sensitivity}
	\end{figure}
	
	To test this model, we build our sample from the second release of the Burst Alert Telescope (BAT) AGN Spectroscopic Survey (BASS DR2), which provides the most complete census of nearby, X-ray-bright AGN currently available\footnote{\href{https://www.bass-survey.com}{https://www.bass-survey.com}}. The X-ray properties are taken from the spectral analysis of the \textit{Swift}/BAT 70-month catalog presented by \citet{ricci_bat_2017}, from which we adopt the intrinsic, absorption-corrected $2$--$10$~keV luminosity. We extrapolate it to the $0.1$--$100$~keV band of the model (\Cref{sec:model}) assuming a power law with photon index 2, so that $L_X$ is a factor $\ln(100/0.1)/\ln(10/2) \sim 4.3$ larger than the $2$--$10$~keV luminosity. Black hole masses, $M_{\rm BH}$, and redshifts, $z$, are taken from the BASS DR2 AGN catalog \citep{koss_bass_2022}, except for three sources whose masses are taken from the literature (see \Cref{tab:sample}). These values are kept fixed for all sources, both in the fiducial model and in the further tests of \Cref{sec:kde}. The black hole mass sets both the gravitational radius $r_g$, and hence the size $R$ of the reconnection layer, and the Eddington luminosity $L_\mathrm{Edd}$ entering $\lambda_{X,\mathrm{Edd}}$ (\Cref{sec:model}), while the redshift provides the luminosity distance, $d_L$, required to convert luminosities into fluxes at Earth. Throughout, we adopt a flat $\Lambda$CDM cosmology with $H_0 = 69.32$~km~s$^{-1}$~Mpc$^{-1}$ and $\Omega_m = 0.29$.
	
	From the cross-matched catalog we retain all sources classified as Seyfert galaxies, thereby excluding the sources classified as blazars in BASS \citep{marcotulli_bass_2022}. 
	By further comparing with the BLAZars from litErature (BLAZE) catalog, a blazar catalog with $6301$ confirmed objects for which misclassifications, including the changing-look objects, is expected to be only roughly 5\% \citep{hammerich_blazer1_2026}, we exclude 2MASX J07332681$+$5153560, IGR J13109$-$5552 and 2MASX J03252346$-$5635443, which are listed as Seyferts in BASS but have since been identified as blazars in BLAZE.
	
	As our aim is to identify the model parameters favored by the IceCube data, the selection must not presuppose a value of $\sigma_p$, which sets the shape, peak energy and total power of the predicted spectrum (\Cref{sec:model}). To this end, we calculate the calorimetric neutrino luminosity, $L_\nu^\mathrm{max}$, \Cref{eq:Lnu_max}, which is independent of $\sigma_p$, and is an upper bound on the neutrino luminosity of each source within the model, whether or not it may be attained. We convert it into a muon-neutrino energy flux, $F_{\nu_\mu}^\mathrm{max} = L_\nu^\mathrm{max}/(4\pi d_L^2) /3$, where the additional factor of 1/3 accounts for the expected (1:1:1) flavor composition at Earth \citep{abbasi_characterization_2025, r_abbasi_et_al_characterization_2026}. Since $L_\nu^\mathrm{max} \propto L_X$, this ranking is equivalent to one in intrinsic X-ray flux, with the model fixing the absolute neutrino normalization. A similar approach, in which the neutrino flux is taken to scale with the intrinsic X-ray flux, was adopted by \citet{mukhopadhyay_hidden_2026} to build their candidate sample. We focus on the northern sky ($-5\degr < \delta < 81\degr$), where IceCube observes muon neutrinos against a low atmospheric background, and select sources with $F_{\nu_\mu}^\mathrm{max} > 1.2\times10^{-12}$~erg~cm$^{-2}$~s$^{-1}$. This flux threshold retains the ${\approx}20\%$ brightest sources in that region (\Cref{fig:sample-sensitivity}). 
	
	We omit \ngc{} from the sample, since this source was used to develop the hypothesis for this neutrino production mechanism. While both sources are above the flux threshold, we treat NGC~6921 and MCG~+04-48-002 as a single entry. The two galaxies form a dual-AGN system, with a projected separation of 91\arcsec{} (25.3 kpc), detected by \textit{Swift}/BAT as the single source SWIFT~J2028.5+2543. \textit{NuSTAR} resolves it above 10 keV into two Compton-thick nuclei that contribute comparably to the BAT flux \citep{koss_nustar_2016}. Given the angular resolution of IceCube, both lie in the same direction on the sky, so a neutrino excess there cannot be attributed to either component. Therefore, we consider these two sources as a single entry for which we adopt the published intrinsic properties of NGC~6921. This choice is conservative: of the two components, NGC~6921 has both the lower intrinsic luminosity and the lower Eddington ratio (\Cref{tab:sample}), and hence the lower predicted neutrino flux, while MCG~+04-48-002 shows significant X-ray variability between epochs \citep{koss_nustar_2016}, which makes its intrinsic luminosity less certain. 
	
	Although Seyfert galaxies are typically radio-quiet, the BASS classification relies only on optical spectroscopy, so the sample also includes some nearby radio-loud objects (e.g., 3C~111, 3C~390.3, and Cygnus~A), as already noted by \ICEvidence{}. The resulting final sample consists of 82 Seyfert galaxies, which constitute the targets of the simulations described in the following sections. The sources and their cataloged parameters are listed in \Cref{tab:sample}.
	
	\subsection{IceCube Data Analysis}
	\label{sec:icecubepy}
	
	We perform our simulations with \texttt{icecubepy} \citep[][in prep.]{lincetto_icecubepy_2026}, an open-source Python framework, previously applied to candidate neutrino-emitter blazars \citep{lincetto_investigating_2025}. 
	It implements an unbinned maximum-likelihood point-source analysis of the IceCube 10-year public muon-track dataset \citep{braun_methods_2008, aartsen_time-integrated_2020,icecube_collaboration_icecube_2021}.
	
	The public dataset comprises $1\,134\,450$ through-going track-like events (labeled by IceCube \texttt{PSTracks v3}) recorded between 2008 and 2018, divided into ten data-taking seasons covering the partial 40-, 59-, and 79-string detector configurations and the complete 86-string array. Each event is characterized by its arrival time, reconstructed direction, reconstructed muon energy $E_\mu$ (the energy proxy), and an angular error estimator $\alpha$. Each season is accompanied by an IRF consisting of an effective area, $A_\mathrm{eff}(E_\nu, \delta)$, and a smearing matrix mapping the true neutrino properties ($E_\nu$, $\delta$) onto the observables ($E_\mu$, $\Psi$, $\alpha$), where $\Psi$ is the angular separation between the true and reconstructed directions, $E_\nu$ is the neutrino true energy, and $\delta$ is the incoming declination.
	
	\subsubsection{Likelihood and test statistic}
	
	For a source at celestial coordinates $\vec{x}_s$, the likelihood over the $N$ events in the sample reads
	\begin{equation}
		\mathcal{L}(n_s, \gamma) = \prod_{i=1}^{N} \left[ \frac{n_s}{N}\, \mathcal{S}_i + \left(1 - \frac{n_s}{N}\right) \mathcal{B}_i \right],
		\label{eq:llh}
	\end{equation}
	where $n_s$ is the number of signal events, $\gamma$ is the spectral index of the assumed power-law neutrino spectrum, and $\mathcal{S}_i$ and $\mathcal{B}_i$ are the signal and background probability density functions (PDFs) evaluated on the observables of event $i$. Both PDFs factorize into independent spatial and energy terms. The spatial signal PDF is modeled as a bivariate Gaussian centered on the source position with width $\alpha_i$, while the energy PDF encodes the probability of observing an event with energy proxy $E_i$ given the assumed source spectrum at declination $\delta$. Since no Monte Carlo sample accompanies the public release, the background PDFs are built directly from the data. In particular, as the event rate is uniform in right ascension for the detector at the South Pole, the spatial background PDF depends only on declination.
	
	Hypothesis testing is performed through the likelihood-ratio test statistic
	\begin{equation}
		\mathrm{TS} = -2 \ln \frac{\mathcal{L}(n_s = 0)}{\mathcal{L}(\hat{n}_s, \hat{\gamma})},
		\label{eq:ts}
	\end{equation}
	where $\hat{n}_s$ and $\hat{\gamma}$ maximize the likelihood. Because Wilks' theorem does not strictly apply here, as it holds as the number of events approaches infinity, significances are not derived from an asymptotic $\chi^2$ distribution \citep{wilks_large-sample_1938, cash_parameter_1979}. Instead, the background TS distribution is built empirically from a large number of pseudo-experiments in which the right ascension of each event is randomized, removing any spatial correlation while preserving the declination-dependent event rate. Local $p$-values follow from the fraction of background trials exceeding the observed TS, with the tail of the distribution above the $3\sigma$ quantile modeled by a truncated $\Gamma$ function to allow reliable estimation of small $p$-values \citep[][in prep.]{lincetto_icecubepy_2026}.
	
	\subsection{Test-statistic maps}
	\label{sec:tsmaps}
	To localize excesses rather than test a single fixed position, the likelihood of \Cref{eq:llh} is evaluated on a grid of trial positions, i.e., a TS map, covering a region of interest of $3\degr \times 3\degr$ centered on each source, pixelized with a bin size of $0.11\degr$, equivalent to a Hierarchical Equal Area isoLatitude Pixelization (\texttt{HEALPix}) grid with $N_\mathrm{side} = 512$ \citep{gorski_healpix_2005}. At each pixel, $n_s$ and $\gamma$ are fitted to maximize the likelihood ratio, and the resulting TS (\Cref{eq:ts}) is assigned to that pixel; the position and significance of the excess are then extracted from the map. The information, and the pixel coordinates, are stored in a \texttt{Maps} object from \texttt{gammapy}\footnote{\href{https://docs.gammapy.org/2.1/}{https://docs.gammapy.org/2.1/}}. 
	
	Each TS map is scanned for local maxima with an iterative peak-finding procedure. First, the original map is linearly interpolated to smooth the search surface. Starting from the highest-TS pixel of the map, contours are traced at TS levels
	\begin{equation}
		\mathrm{TS}_\mathrm{c} = \mathrm{TS}_\mathrm{max} - \Delta\mathrm{TS}(\kappa),
		\label{eq:contour}
	\end{equation}
	where $\Delta\mathrm{TS}(\kappa)$ are the two-degree-of-freedom thresholds for the  tested confidence levels \citep{cash_parameter_1979}. These contours delimit the confidence region for the localization of the excess, and are distinct from its detection significance, which is evaluated separately from the background TS distribution at the source declination (\Cref{sec:icecubepy}). A local maximum is retained as a cluster only if the contours it produces are morphologically consistent with a point-like excess. At each level the contour enclosing the peak is fitted with an ellipse and rejected if it crosses the boundary of the region of interest, remains open in its interior, is strongly elongated or poorly described by the fitted ellipse, or overlaps a previously identified cluster, which would otherwise duplicate the same excess. 
	
	A source is considered associated with a cluster if its catalog position lies within any of the retained contours of that cluster. Since the contours are nested, this is equivalent to the source lying inside the outermost contour. For an associated source, the best-fit parameters $(\hat{n}_s, \hat{\gamma})$ and the $\mathrm{TS}$ are taken from the pixel at the cluster maximum, $\mathrm{TS}_\mathrm{max}$, rather than from the pixel at the catalog position. An example is shown in \Cref{fig:ngc4151}.
	
	\section{Methods}
	\label{sec:methods}
	\subsection{Simulating the reconnection-powered coronal neutrinos}
	We use \texttt{icecubepy} to assess the detectability of the coronal neutrino emission predicted in \Cref{sec:model}. For each source, we fix $M$ and $L_X$ to their measured values and compute the neutrino spectrum for four values of the proton magnetization, $\sigma_p = \{10^3$, $10^4$, $10^5$, $10^6$\}, thereby scanning the only unconstrained parameter of the model. We compute neutrino spectra using the templates of \citet{karavola_diffuse_2026}, produced with the leptohadronic code \athena{} \citep{dimitrakoudis_time-dependent_2012} accounting for muon and pion cooling, and take one third of the all-flavor output as the muon-neutrino flux at Earth (\Cref{sec:sample}).
	
	Each spectrum is convolved with the IRF at the source declination to obtain the expected signal events for the 10-year exposure of the dataset. Then, the sampled events are injected on top of a background realization, obtained by randomizing the right ascension of all events in the dataset. In particular, the number of injected events is a Poisson variable with the model expectation as its mean. Since our aim is to characterize the recovery of a signal that is present, we condition the sampling on at least one event over the 10-year period. 
	
	Each realization is analyzed over a TS map as explained in \Cref{sec:tsmaps}. Repeating this procedure over many realizations yields the distribution of recovered significances as a function of the model parameters. In particular, for each source, 1000 simulations were produced to assess the cases with $\sigma_p =\{10^3,10^4\}$, while 100 simulations were performed for $\sigma_p =\{10^5,10^6\}$. Because the predicted neutrino flux rises with $\sigma_p$, these latter scenarios should produce larger recovery fractions, which are already well determined with fewer realizations, at a much lower computational cost. To obtain background recovery expectations, we also simulate 1000 trials at the position of each source without injecting a signal.
	
	The simulations provide two quantities for each source and each value of $\sigma_p$, which we use in the remainder of this work. First, the fraction of realizations in which the injected signal is recovered, that is, the model-dependent detection probability of the source. Second, the distribution of the recovered best-fit parameters, namely the number of signal events $n_s$ and the spectral index $\gamma$, which describes what IceCube would measure if the source emitted as predicted by the model. The detection probabilities enter the counting test of \Cref{sec:counting}, while the distributions of recovered spectral parameters are used for the comparison with the model in \Cref{sec:kde}.
	
	\section{Results and discussion}
	\label{sec:results}
	\subsection{Recovered sources in our sample}
	\label{sec:recovered}
	The simulations described in \Cref{sec:methods} provide the expected response of IceCube to the coronal emission of each source under the different values of $\sigma_p$. To put these predictions into perspective, we analyzed the unblinded IceCube data at the positions of the 82 sources in our sample, following the same procedure applied to the simulations (\Cref{sec:tsmaps}). This source-by-source examination provides the detection outcome for each source, which is required both for the counting test of \Cref{sec:counting} and for the comparison with the model in \Cref{sec:kde}. 
	
	We find five sources located within a TS cluster (\Cref{sec:tsmaps}). As each of these sources could potentially be associated with the cluster that contains it, we assign to the source the maximum TS of the cluster; that is, its best-fit parameters and local significance are those of the hotspot (maximum-TS) pixel of the cluster. The best-fit spectral parameters, flux normalizations, and local significances of the five sources are summarized in \Cref{tab:unblinding}. Of these, only two are reasonably well constrained: NGC~4151 and LEDA~15023 stand out with local significances of $3.8\sigma$ and $2.9\sigma$, respectively. Still the significance of the detection is not enough (meaning, $\lesssim 3\sigma$ post-trial) to claim these sources are plausibly neutrino point sources. The remaining sources, NGC 6921/MCG +04-48-002, Mrk~1498, and UGC~3142, lie close to the sensitivity of the analysis; for two of them the best-fit spectral index and/or number of signal events are pinned against the boundaries imposed on the fit ($\gamma\in[1,4]$ and $n_s\in[0,100]$), which produces artificially broad, and in some cases effectively unconstrained, flux normalizations rather than a genuine detection. In the following, we summarize the literature on each of the five recovered sources, including their classification, possible \gray{} counterparts, and their role in the previously mentioned IceCube searches.
	
	\subsubsection{NGC 4151}
\begin{figure}
		\centering
		\includegraphics[width=\linewidth]{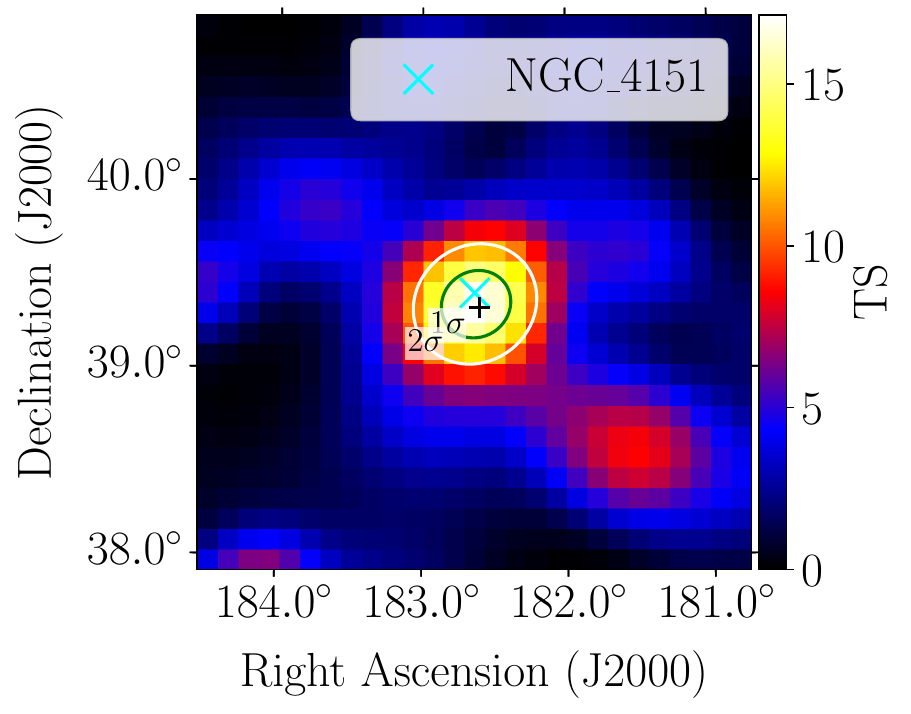}
		\caption{TS map centered at the position of NGC~4151. The source is inside one of the contours drawn from the TS cluster with TS$_{\text{max}}=17.26$ at $4.8'$ from the source.}
		\label{fig:ngc4151}
	\end{figure}

	NGC~4151 is listed as a Sy1.5 source in the BAT 70-month catalog \citep{baumgartner_70_2013}, while it is classified as Sy1 in BASS DR2 \citep{koss_bass_2022}. Across various studies, it has been reported to exhibit changing-look behavior and to host a complex, time-variable X-ray absorber \citep{jana_investigating_2025}. At GeV energies, the region around NGC~4151 was first examined in a stacking search for AGN hosting ultra-fast outflows, yielding an individual significance of $4.2\sigma$ \citep{ajello_gamma_2021}. An analysis of the Fermi Large Area Telescope Fourth Source Catalog (4FGL) \citep{murase_sub-gev_2024} reports two point-like \gray{} sources within $1^\circ$ of NGC~4151. The first, 4FGL~J1211.6+3901, lies $0.4^\circ$ from the galaxy and is associated with the blazar FIRST~J121134.2+390053 \citep{abdollahi_incremental_2022} at $z\approx0.60$ \citep{mostafa_selection_2023}. The second, 4FGL~J1210.3+3928, lies $4.7'$ away and is associated with the high-synchrotron-peaked blazar 5BZB~J1210+3929 \citep[also studied as a potential neutrino point source,][]{stathopoulos_high-energy_2022, buson_extragalactic_2023} at $z=0.616$ \citep{azzollini_physical_2025}. Although some studies identify NGC~4151 as a \gray{} source with high statistical significance \citep[e.g.,][]{peretti_gamma-ray_2025}, others do not report a robust detection at \gray{} energies \citep[][]{murase_sub-gev_2024, abe_very_2025}. In particular, MAGIC detected no very-high-energy emission \citep{abe_very_2025}. NGC~4151 is the most significant association with a cluster of this sample (see \Cref{fig:ngc4151}) appearing in the three previously mentioned IceCube source samples. It appears second in the ranking of 43 sources in the 12-year hard-X-ray search ($2.9\sigma$ post-trial, \ICSearch{}), reaching $3.2\sigma$ local in the disk-corona search (\ICSearchCorona{}), and contributing $3.1\sigma$ local to the 13.1-yr search, where it is one of the 11 sources driving the $3.3\sigma$ population excess (\ICEvidence{}).
	
	\begin{table*}[t]
\caption{IceCube 10-year unblinding results for the five Seyfert galaxies coincident with a TS cluster, ordered by increasing local $p$-value, plus NGC~1068. MCG~+04-48-002, the second counterpart of the BAT source associated with NGC~6921, is listed for comparison; both share the same hotspot and fit.}
\label{tab:unblinding}
\centering
\renewcommand{\arraystretch}{1.5}
\setlength{\tabcolsep}{3pt}
\scriptsize
\resizebox{\textwidth}{!}{%
\begin{tabular}{lcccccccccccc}
\hline\hline
Source & RA & Dec & RA$_{\rm hs}$ & Dec$_{\rm hs}$ & $\theta_{\rm sep}$ & $\log\lambda_{X,\mathrm{Edd}}$ & $\log\lambda_{\rm Edd}^{2-10}$ & TS & $\hat{\gamma}$ & $\hat{n}_s$ & $\phi_{\nu_\mu+\bar{\nu}_\mu}^{1\,\rm TeV, \hat{\gamma}}$ [$F_{\rm lo}$, $F_{\rm hi}$] & $p_{\rm local}$ \\
 & (deg) & (deg) & (deg) & (deg) & (deg) & & & & & & (TeV$^{-1}$cm$^{-2}$s$^{-1}$) & \\
\hline
NGC~4151   & 182.64 & 39.41 & 182.60 & 39.33 & 0.08 & $-2.72$ & $-3.35$ & 17.26 & $2.58^{+0.29}_{-0.25}$ & $41.8^{+14.6}_{-13.1}$ & $1.13\times10^{-11}\,[3.91\times10^{-12},\,2.07\times10^{-11}]$ & $7.22\times10^{-5}$ \\
LEDA~15023 & 65.92  & 4.13  & 66.28  & 4.54  & 0.54 & $-0.23$ & $-0.86$ & 10.05 & $3.64^{+0.36}_{-0.50}$ & $44.7^{+16.8}_{-15.6}$ & $2.16\times10^{-11}\,[9.23\times10^{-12},\,3.53\times10^{-11}]$ & $1.87\times10^{-3}$ \\
NGC~6921   & 307.12 & 25.72 & \multirow{2}{*}{306.91} & \multirow{2}{*}{25.80} & 0.20 & $-3.38$ & $-4.01$ & \multirow{2}{*}{6.60} & \multirow{2}{*}{$3.80^{+0.20\dagger}_{-2.68}$} & \multirow{2}{*}{$29.4^{+14.2}_{-12.7}$} & \multirow{2}{*}{$9.26\times10^{-12}\,[9.81\times10^{-15},\,1.71\times10^{-11\dagger}]$} & \multirow{2}{*}{$1.13\times10^{-2}$} \\
MCG~+04-48-002 & 307.15 & 25.73 & & & 0.22 & $-2.32$ & $-2.95$ & & & & & \\
Mrk~1498   & 247.02 & 51.78 & 247.15 & 51.31 & 0.47 & $-0.62$ & $-1.25$ & 3.88  & $3.74^{+0.26}_{-2.67}$ & $19.3^{+12.4}_{-10.7}$ & $5.88\times10^{-12}\,[1.37\times10^{-12},\,1.40\times10^{-11}]$ & $4.92\times10^{-2}$ \\
UGC~3142   & 70.94  & 28.97 & 70.47  & 28.89 & 0.43 & $-2.25$ & $-2.88$ & 3.39  & $4.00^{+0.00\dagger}_{-1.51}$ & $19.5^{+80.5\dagger}_{-19.5\dagger}$ & $4.98\times10^{-12}\,[0^\dagger,\,7.69\times10^{-11\dagger}]$ & $6.74\times10^{-2}$ \\
\hline
NGC~1068  & 40.67  & -0.01 & 40.90  & -0.40 & 0.37 & $-1.47$ & $-2.10$ & 28.58  & $3.24^{+0.37}_{-0.25}$ & $65.2^{+15.8}_{-14.7}$ & $4.34\times10^{-11}\,[2.78\times10^{-11},\,5.94\times10^{-11}]$ & $1.09\times10^{-7}$ \\
\hline
\end{tabular}}
\tablefoot{Col. (2)--(3): BASS catalog right ascension and declination, in degrees. Cols. (4)--(5): right ascension and declination of the best-fit IceCube hotspot, in degrees. Col. (6): angular separation between the catalog position and the best-fit hotspot, in degrees. Col. (7): X-ray Eddington ratio, $\lambda_{\rm Edd}=L_{0.1-100\,\rm keV}/L_{\rm Edd}$. Col. (8): $2$--$10$~keV Eddington ratio, $\lambda_{\rm Edd}^{2-10}=L_{2-10\,\rm keV}/L_{\rm Edd}$. Col. (9): test statistic. Col. (10): best-fit spectral index. Col. (11): best-fit flux normalization at 1~TeV, in TeV$^{-1}$\,cm$^{-2}$\,s$^{-1}$, with the 68\% profile-likelihood interval $[F_{\rm lo},F_{\rm hi}]$. Col. (13): local pre-trial $p$-value. $\dagger$ Bound truncated at, or a direct consequence of, an imposed fit boundary ($\gamma\in[1,4]$ and $n_s\in[0,100]$).}
\end{table*}
	
	\subsubsection{LEDA 15023}
	LEDA~15023 is a Compton-thin Sy2 (log$\,N_{\rm H}\approx23.8$) in both the BAT 70-month and BASS DR2 classifications, notable in the literature as a merging galaxy with kpc-scale radio lobes and extended ionized/thermal outflows rather than a true jet \citep{fischer_dissection_2019}. It has no Fermi-LAT counterpart and does not appear in any of the three IceCube source search lists; its intrinsic 20--50~keV flux falls only $\sim$2\% short of the flux threshold used to build the 47-source sample of \ICEvidence{}, so its absence is a selection artifact.
	
	\subsubsection{NGC 6921 / MCG~+04-48-002}
	NGC~6921 is a Compton-thick Sy2 (log$\,N_{\rm H}\approx24.2$) that forms a resolved dual-AGN system with MCG~+04-48-002 (also Compton-thick), blended within the same Swift-BAT source \citep{koss_nustar_2016}. All three IceCube papers report this direction under the name \saysay{MCG~+04-48-002}, using flux values that \cite{ricci_bat_2017} attribute mainly to MCG~+04-48-002. However, \textit{NuSTAR} finds that the two nuclei contribute comparable intrinsic fluxes \citep{koss_nustar_2016}. The neutrino result therefore applies to the blended pair, leaving both NGC~6921 and MCG~+04-48-002 as possible sources. The pair appears in all three catalogs, ranking 4th of 43 in the 12-year search ($p_{\rm local}=0.06$), reaching $\sim$2.6$\sigma$ in the disk-corona search, and contributing $1.7\sigma$ local to the 13.1-yr search as one of the 11 excess sources. Neither source has a Fermi-LAT counterpart.
	
	\subsubsection{Mrk 1498}
	Mrk~1498 is Compton-thin ($\log{N_{\rm H}\approx23.23}$) cataloged as an intermediate Seyfert Sy1.9 in BASS DR2 but Sy1 in the BAT 70-month catalog. It is hosted by two giant radio lobes with a projected linear size of 1.1 Mpc. Its radio structure is morphologically symmetric with no evidence of relativistic beaming, consistent with its unbeamed Seyfert classification \citep{bruni_discovery_2019, hernandez-garcia_young_2019}. It has no Fermi-LAT counterpart. Mrk~1498 is not part of the 12-year or disk-corona IceCube samples, but is one of the 47 sources of the 13.1-yr search, where it contributes $1.7\sigma$ local significance as one of the 11 sources of the population excess.
	
	\subsubsection{UGC 3142}
	UGC~3142 is classified as Sy1 in the BAT 70-month catalog but as Sy1.9 in BASS DR2, based on a secure broad H$\alpha$ detection with no corresponding broad H$\beta$ component. It is only mildly obscured (Compton-thin, $\log N_{\rm H}\approx22.34$) and otherwise essentially unstudied in the literature, with no dedicated X-ray, radio, or \gray{} analysis found. It has no 4FGL-DR4 counterpart and does not appear in any of the three IceCube catalogs, its intrinsic hard X-ray flux lying below the selection thresholds of all three analyses. In addition, it lies at $\sim0.76\degr$ from another source in our sample, LEDA~86269. While UGC~3142 is ${\approx}4$ times more luminous in X-rays than LEDA~86269, LEDA~86269 is about twice as close, so both sources have similar maximum neutrino fluxes in the model. However, the TS cluster associated with UGC~3142 does not enclose the position of LEDA~86269. We therefore attribute the excess to UGC~3142, although a contribution from LEDA~86269 cannot be fully excluded.
	
	\subsubsection{Comparison with literature}
	More broadly, we cross-matched our 82 sources with the samples of the three published IceCube searches for neutrino emission from X-ray-bright AGN: the 12-year search of 43 hard-X-ray sources of \ICSearch{}; the disk-corona-model search of \ICSearchCorona{}, using 2011--2022 Northern-sky tracks on 27 Seyferts selected by their 2--10~keV flux relative to NGC~1068; and the 13.1-yr search of \ICEvidence{}, on 47 sources selected by their 20--50~keV flux relative to NGC~1068 and absent from \gray{} catalogs. Of our sources, 32, 27, and 43 are included in these three samples, respectively; 47 appear in at least one of them, 21 in all three, and 35 in none. Our sample thus contains the full sample of \ICSearchCorona{}, as well as 9 of the 11 sources driving the $3.3\sigma$ population-level excess of \ICEvidence{}, including three of our five recovered sources: NGC~4151, Mrk~1498, and NGC~6921/MCG~+04-48-002.
	
	On the other hand, NGC~7469, CGCG~420-015, and Cygnus~A, among the sources driving the excess of \ICEvidence{}, are in our sample but are not associated with any TS cluster. This mainly reflects the different data and the different definition of recovery. We use the public 10-year track sample recorded between 2008 and 2018, whereas \ICSearchCorona{} and \ICEvidence{} use more recent event selections extending to 2022 and 2023, respectively. In particular, the excess at NGC~7469 in \ICEvidence{} is dominated by two events above 100~TeV, the alerts IC220424A and IC230416A \citep{sommani_two_2025, abbasi_evidence_2026a}, recorded in 2022 and 2023, i.e., after the end of the public data set. Moreover, these searches evaluate the likelihood at the catalog position of each source, whereas we require the source to lie within a point-like TS cluster (\Cref{sec:tsmaps}). Conversely, the recovery of LEDA~15023 is a consequence of our selection, as it is not included in any of the other samples. 
	
	Using the same public data, \citet{neronov_neutrino_2024} selected the nearby Seyferts expected to be detectable assuming a neutrino flux proportional to the hard X-ray flux and normalized to \ngc{}, and reported ${\sim}3\sigma$ excesses from NGC~4151 and NGC~3079. Our recovery of NGC~4151 is consistent with their result, whereas NGC~3079, with $\log(L_{2-10\mathrm{\,keV}}/{\rm erg\,s^{-1}}) = 41.3$ at $z = 0.0035$, falls about an order of magnitude below our flux threshold. This Compton-thick source would instead pass our threshold with the NuSTAR-based intrinsic luminosity adopted by \citet{neronov_neutrino_2024}, more than an order of magnitude higher. We adopt the intrinsic luminosities of \citet{ricci_bat_2017}, derived for the whole BAT 70-month sample, so that all sources are treated homogeneously.
	
	Our selection follows the same principle as that of \citet{mukhopadhyay_hidden_2026}, who ranked jet-quiet AGN by their intrinsic X-ray flux, since in magnetically powered corona models the neutrino flux scales with it. Their threshold, set by the $5\sigma$ discovery potential of IceCube-Gen2, retains only 28 sources over the whole sky. In addition to \ngc{}, eight objects fall within our declination range, six of which are included in our sample: NGC~4151, UGC~3374, Mrk~3, NGC~3227, IRAS~05078+1626, and NGC~5506. Of the remaining two, Mrk~348 is classified as a blazar in BASS DR2 and thus excluded from our Seyfert parent sample (\Cref{sec:sample}), whereas NGC~7479 lies just below our flux threshold. Of these, only NGC~4151 is recovered in the current data, in line with their forecasts. The remaining four recovered sources rank only between the 50th (26th if the MCG~+04-48-002 properties were adopted) and 68th positions of our sample in intrinsic X-ray flux. 
	
	The intrinsic X-ray luminosity is also used as a proxy for the neutrino luminosity by \citet{carpio_multimessenger_2026}, who expect $L_\nu \propto L_X$ in their stochastic-acceleration model, in which the corona is nearly calorimetric. They find that the inferred neutrino luminosities of the brightest neutrino-active Seyferts agree with this relation to within about $1$–$2\sigma$. As they point out, however, the IceCube measurements of individual sources other than \ngc{} are subject to large statistical fluctuations, and the intrinsic X-ray luminosity is uncertain, both for Compton-thick sources and, owing to variability, for Compton-thin ones such as NGC~4151, so that the recovered sources need not follow the X-ray ranking. In the reconnection model, moreover, the X-ray flux sets only the maximum neutrino flux, $F_{\nu_\mu}^\mathrm{max}$, while the fraction of it actually attained depends on $\sigma_p$ and on the compactness of the corona (\Cref{sec:model}).
	
	\subsection{Collective excess with a binomial test}
	\label{sec:binomial}
	We test for a collective excess among the 82 sources of our sample by means of a binomial test (e.g., \ICSearchCorona{}, \ICEvidence{}). While the sample itself is selected considering the maximum output of the model, the test makes no use of the predicted spectra: it relies only on the local $p$-values from the generic power-law fit, and is therefore independent of $\sigma_p$. The NGC~6921/MCG~+04-48-002 pair, which shares a single TS cluster, enters
	the test as one entry with one local $p$-value (\Cref{sec:sample}). For target objects associated with a TS cluster (\Cref{sec:tsmaps}), the local \(p\)-value is evaluated at the pixel corresponding to the maximum TS within the cluster. For sources for which no TS cluster can be associated, the local \(p\)-value is evaluated at the source's catalog position. For the $N=82$ sources in our sample, the local $p$-values $p_1,\dots,p_N$ obtained from the likelihood fit on the data are sorted in ascending order, $p_{(1)} \le \dots \le p_{(N)}$, and for every rank $k=1,\dots,N$ we compute the probability of observing $k$ or more sources with a $p$-value at or below $p_{(k)}$ under the background-only hypothesis,
	\begin{equation}
		p_\mathrm{binom}(k) = \sum_{i=k}^{N} \binom{N}{i}\, p_{(k)}^{\,i}\, \left(1-p_{(k)}\right)^{N-i}.
		\label{eq:pbinom}
	\end{equation}
	The minimum of $p_\mathrm{binom}(k)$ over the scan, $p_\mathrm{binom}^\mathrm{min}$, and the rank $k^\star$ at which it occurs together quantify the collective excess and identify the subset of sources driving it. Because scanning over $k$ introduces its own trial factor, $p_\mathrm{binom}^\mathrm{min}$ is not itself a calibrated significance. We therefore calibrate it with background-only pseudo-experiments: in each one, event data are scrambled in right ascension and the local $p$-values of all sources are evaluated on a region of interest that replicates the original data. The trials-corrected $p$-value is the fraction of pseudo-experiments whose $p_\mathrm{binom}^\mathrm{min}$ is at or below the observed one. The binomial test thus probes whether the sample as a whole, rather than any individual source, shows an excess over background.
	\begin{figure}
		\centering
		\includegraphics[width=\linewidth]{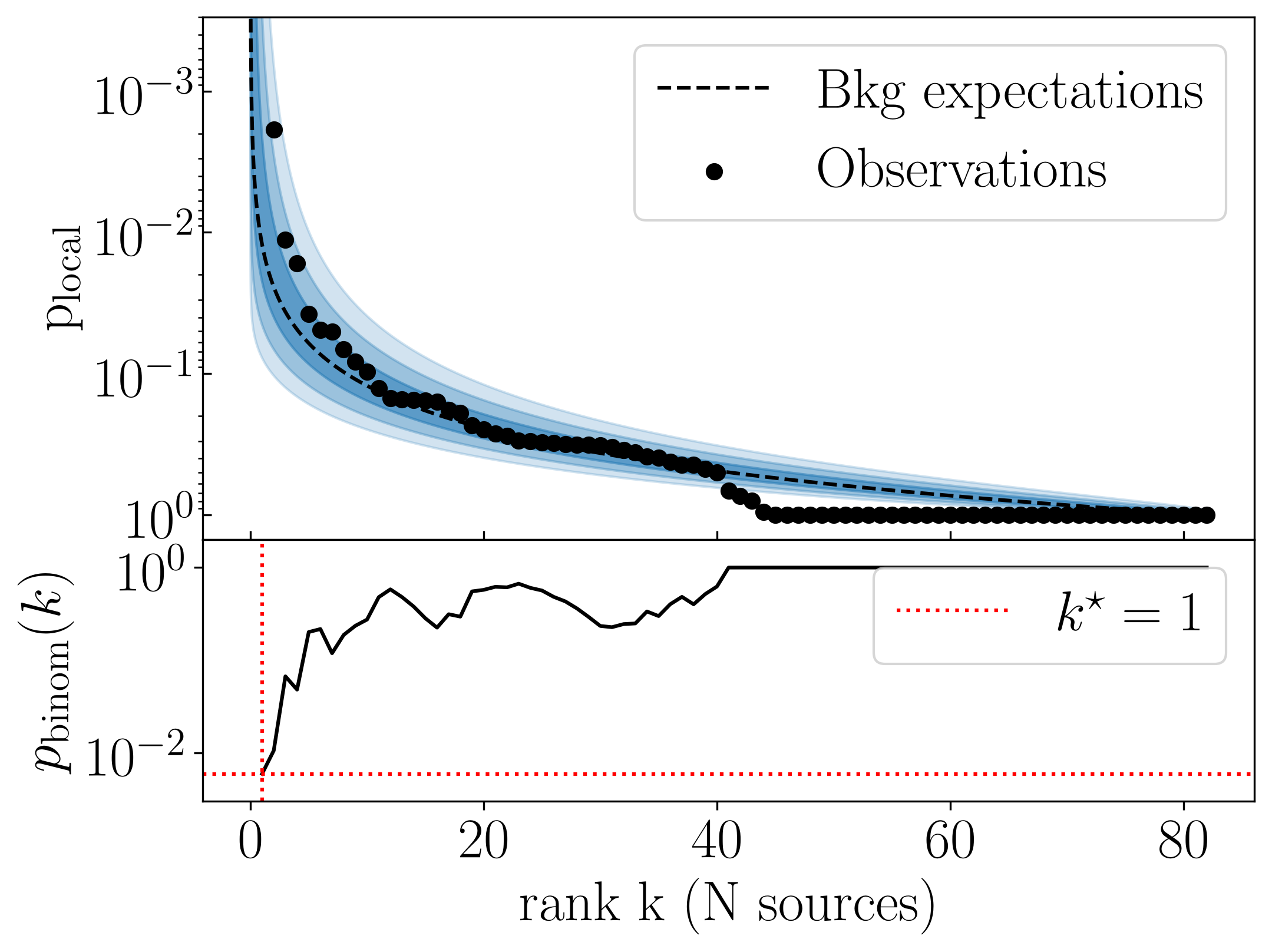}
		\caption{Binomial test for our sample. \textit{Top}: Sorted local $p$-values of the 82 sources (black dots), compared with the background expectation for uniformly distributed $p$-values (dashed black line) and its $1\sigma$, $2\sigma$, and $3\sigma$ intervals (shaded blue regions). \textit{Bottom}: Binomial probability $p_\mathrm{binom}(k)$ as a function of rank $k$. The dotted red lines mark the minimum, $p_\mathrm{binom}^\mathrm{min} = 5.9\times10^{-3}$, reached at $k^\star = 1$ (NGC~4151).}
		\label{fig:binomial}
	\end{figure}
	
	Over the full sample, the scan reaches its minimum at $k^\star = 1$, with $p_\mathrm{binom}^\mathrm{min} = 5.9\times10^{-3}$ ($2.5\sigma$), corresponding to NGC~4151, the most significant source in our sample (see \Cref{fig:binomial}). After correcting for the scan over $k$ using $\sim2\times10^4$ background pseudo-experiments, the significance reduces to $p_\mathrm{post} = 0.063$ ($1.5\sigma$ post-trial). To test whether a collective excess persists beyond this source, we repeated the scan excluding NGC~4151 and found no significant excess among the remaining sources. The weak pre-trial excess of the full sample is therefore carried entirely by NGC~4151, and no population-level signal is present in our sample.
	
	\subsection{Expected number of detections and model composition}
	\label{sec:counting}
	Applying the recovery pipeline to each simulation, we can determine the expected recovery rate for each model for each source $i$, $p_{i,\sigma}$. To do so, we can consider each simulation a Bernoulli trial with 2 possible outcomes: $D_i=1$ being \saysay{detected} and $D_i=0$ being \saysay{undetected}. While the total number of detections in a given set of simulations is expected to be binomially distributed, the detection probability for each model–source pair is not known exactly and must be inferred from a finite number of simulations. Since the uncertainty of this recovery probability depends on the total number of simulations, we account for it by drawing $p_{i,\sigma}$ from an uncertainty distribution which we model as a Beta distribution,
	\begin{equation}
		\label{eq:Beta}
		p_{i,\sigma} \sim {\rm Beta}\left(k_{i,\sigma}+\frac{1}{2},M_{i,\sigma}-k_{i,\sigma}+\frac{1}{2}\right),
	\end{equation}
	where $k$ is the number of \saysay{detected} trials and $M$ is the total number of simulations for each source–model combination. This choice also avoids boundary cases where $k=0$ and $k=M$. The background recovery probability $p_{i,{\rm bkg}}$ is obtained in the same way from the background trials.
	
\begin{figure}
		\centering
		\includegraphics[width=\linewidth]{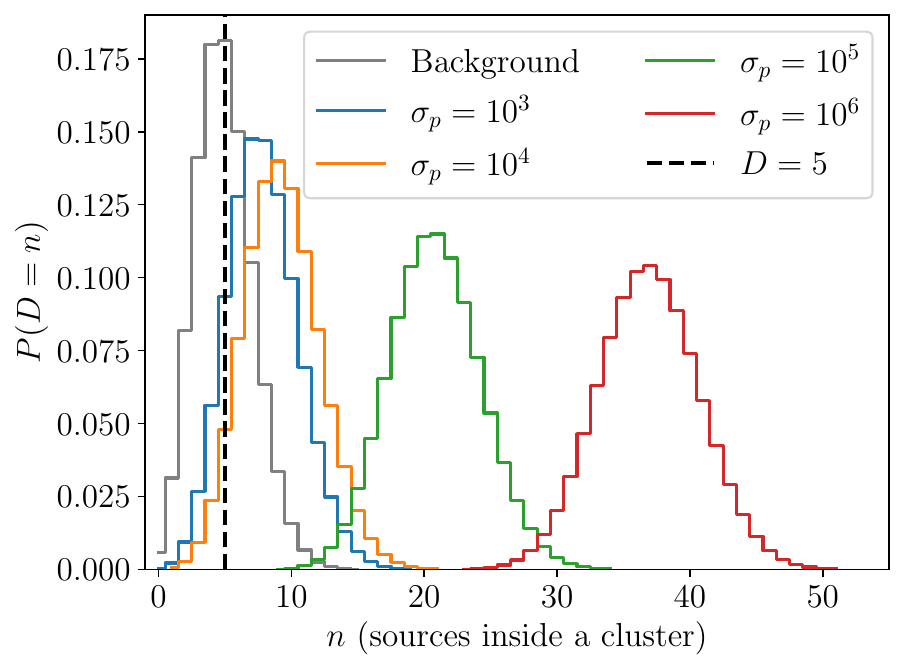}
		\caption{Poisson-binomial distributions for the different tested models given the sets of simulations over the 82 sources in our sample. The vertical dashed line is positioned at $n=D=5$, as this is the total number of recovered sources when unblinding the data.}
		\label{fig:counting}
	\end{figure}

	We begin by considering the scenario where every source emits neutrinos with an identical magnetization parameter. This allows us to estimate, from the simulations, the overall number of sources we should be able to retrieve under a conditional common model, i.e., with the same $\sigma_p$ with at least one injected event. Since the $p_{i,\sigma}$ differ across sources, the total number of recovered sources follows a Poisson-binomial distribution. These distributions are shown in \Cref{fig:counting}. From them, we compute the probability of recovering at most $n$ sources as the cumulative distribution function evaluated at $n$. In the unblinded data we recover $D=\sum_{i=1}^{82}D_i=5$ sources following our definition in \Cref{sec:tsmaps} (the NGC~6921/MCG~+04-48-002 pair is counted once, consistent with its treatment as a single entry in the sample and in the simulations; \Cref{sec:sample}). The probabilities of observing no more than five sources under each scenario are listed in \Cref{tab:counting}. In addition, we calculate upper limits using the modified frequentist $\text{CL}_{\text{s}}$ (confidence level) method \citep{read_presentation_2002}. The exclusion confidence is defined as the ratio $\text{CL}_\text{s} = P(N \le 5 \mid \sigma_p) / P(N \le 5 \mid \text{back})$. A model scenario is considered excluded at the 95\% confidence level if $\text{CL}_\text{s} \le 0.05$. The $\sigma_p=10^3$ and $10^4$ scenarios remain compatible within $2\sigma$ (\Cref{tab:counting}, top). Conversely, the two other more optimistic models are excluded, at close to $5\sigma$ for $\sigma_p=10^5$ and well beyond $5\sigma$ for $\sigma_p=10^6$.
	
	These results rely on injections conditioned on at least one signal event (\Cref{sec:methods}), which overestimate the recovery probability of faint sources and therefore represent an optimistic scenario for detection. The effect can be quantified by weighting with the probability that a source contributes no events, $e^{-\mu_{i,\sigma}}$, in which case the realization is equivalent to a background trial \citep{johnson_univariate_2005}:
	\begin{equation}
		\label{eq:p_uncond}
		p_{i,\sigma}^{\rm uncond} = e^{-\mu_{i,\sigma}}\, p_{i,{\rm bkg}} + \left(1-e^{-\mu_{i,\sigma}}\right) p_{i,\sigma},
	\end{equation}
	where $\mu_{i,\sigma}$ is the expected number of signal events. With these probabilities, the expected number of recovered sources decreases by $\sim2$ for all scenarios. The resulting values are listed at the bottom of \Cref{tab:counting}. In particular, the exclusion of $\sigma_p=10^5$ and $10^6$ is unaffected, whereas the $\sigma_p=10^3$ and $10^4$ scenarios become even more compatible with the data ($\text{CL}_\text{s}=0.94$ and $0.45$).
	
	\begin{table}
\caption{Probabilities and $\text{CL}_\text{s}$ values for observing at most five recovered sources under each scenario, for the conditioned injections (top) and after the correction of \Cref{eq:p_uncond} (bottom).}
\label{tab:counting}
\centering
\begin{tabular}{l c c}
\hline\hline
Scenario ($\sigma_p$) & $P(N \le 5 \mid \sigma_p)$ & $\text{CL}_\text{s}$ \\
\hline
\multicolumn{3}{c}{Conditioned} \\
\hline
$10^3$     & $1.88\times10^{-1}$  & $3.03\times10^{-1}$ \\
$10^4$     & $8.40\times10^{-2}$  & $1.35\times10^{-1}$ \\
$10^5$     & $<10^{-7}$   &      $1.40\times10^{-7}$ \\
$10^6$     & $<10^{-7}$ & $<10^{-7}$ \\
\hline
\multicolumn{3}{c}{Unconditional} \\
\hline
$10^3$     & $5.87\times10^{-1}$  & $9.45\times10^{-1}$ \\
$10^4$     & $2.79\times10^{-1}$  & $4.49\times10^{-1}$ \\
$10^5$     & $4.96\times10^{-7}$  & $7.98\times10^{-7}$ \\
$10^6$     & $<10^{-7}$ & $<10^{-7}$ \\
\hline

Background & $6.21\times10^{-1}$  & 1.00 \\
\hline
\end{tabular}
\end{table}
	
	This, however, does not exclude the possibility that a subset of sources has a high magnetization parameter, but it can be excluded that high magnetization is a common property of the overall population. In other words, it should be possible to find the fraction of sources with a given $\sigma_p$ value that reproduce, to a certain significance, the observations. To do so, we can define the predicted probability that a source will be detected given a model composition such that $\sum_\sigma f_\sigma = f_3+f_4+f_5+f_6=1$, where $f_\sigma$ is the fraction of sources that produce neutrinos with given $\sigma_p$. The recovery probability $p_{i,\sigma}$ is estimated from \Cref{eq:Beta}. Because the recovery probability $p_{i,\sigma}$ is not a single point estimate but a random variable described by a distribution, propagating this simulation-based uncertainty requires us to perform a Monte Carlo simulation: for every source, model, and realization $r$, we draw an independent sample $p_{i,\sigma}^{r}$ from the corresponding distribution.
	
	For a given model composition, the predicted probability that source $i$ is detected in each Monte Carlo realization is then:
	\begin{equation}
		\begin{split}
			P(D_i=1) =q_i^{r} &= \sum_\sigma f_\sigma p_{i,\sigma}^{r} \\ 
			&= f_3p_{i3}^{r}+f_4p_{i4}^{r}+f_5p_{i5}^{r}+f_6p_{i6}^{r}.
		\end{split}
	\end{equation}
	This probability should follow a Bernoulli distribution \citep{mackay_information_2003}, and thus, assuming the 82 source outcomes are independent, we can write the likelihood of observing the entire dataset for a given model composition and Monte Carlo realization as $L^{r}(\sum f_\sigma\mid D) = \prod_{i=1}^{82}\left(q_i^{r}\right)^{D_i}\left(1-q_i^{r}\right)^{1-D_i}$ \citep[e.g.,][]{hu_bernoulli_2020, veske_enhancing_2025}. By taking the logarithm of it, we get:
	\begin{equation}
		\ln L^{r} = \sum_{i=1}^{82}\left[D_i\ln{\left(q_i^{r}\right)}+(1-D_i)\ln{\left(1-q_i^{r}\right)}\right],
	\end{equation}
	which can be maximized by varying each $f_\sigma$ between $[0,1]$ keeping the condition $\sum_\sigma f_\sigma=1$.
	
	Since the recovery probabilities $p_{i,\sigma}$ are estimated from a finite number of simulations, the likelihood must be marginalized over their uncertainty. We therefore repeat the calculation of $\ln L^{r}$ for $N_{\rm MC}$ independent realizations of the recovery probabilities and calculate the marginalized likelihood as:
	$L({\scriptstyle \sum} f_\sigma\mid D) = \sum_{r=1}^{N_{\rm MC}} \exp\left(\ln L^{r}\right) / N_{\rm MC}$,
	or, equivalently, its logarithm:
	\begin{equation}
		\ln L({\scriptstyle \sum} f_\sigma\mid D) = \ln\left[\frac{1}{N_{\rm MC}}\sum_{r=1}^{N_{\rm MC}} \exp\left(\ln L^{r}\right)\right].
	\end{equation}
	In our analysis, we use $N_{\rm MC}=10^5$ Monte Carlo realizations.
	
	As a result, this function is maximized when assuming that all sources have $\sigma_p=10^3$, as it can be seen in \Cref{fig:counting}. The maximum marginalized log-likelihood is $\ln L=-19.363$, with $f_\sigma=[1,0,0,0]$. Considering this result, and exploiting the fact that a log-likelihood ratio between two hypotheses should follow a $\chi^2$ distribution, i.e., Wilks' theorem, we can determine the upper limits on each fraction from its profile likelihood. In this case, we obtain a $1\sigma$ upper limit of $f_4\sim37\%$, and $2\sigma$ upper limits of $f_5\sim15\%$ and $f_6\sim9\%$. Using the unconditional recovery probabilities of \Cref{eq:p_uncond} instead, the upper limits loosen only marginally, to $f_4\sim41\%$ ($1\sigma$), and $f_5\sim17\%$ and $f_6\sim12\%$ for the $2\sigma$ upper limit.
	
	We note that adopting the properties of MCG~+04-48-002, instead of NGC~6921, would only modify the recovery probability of one of the 82 sources, changing the expected number of recovered sources by less than one. This would marginally shift the $\text{CL}_\text{s}$ of \Cref{tab:counting} and the upper limits on $f_\sigma$ without affecting our results.
	
	\subsection{Comparing the model expectations with observed data}
	\label{sec:kde}
	Finally, we compare the best-fit parameters obtained from the unblinded data with those recovered from our simulations under each value of $\sigma_p$. We focus on two sources. NGC~4151 is the most significant source in our sample and the one with the best-constrained fit. NGC~1068 is the prototype for which the coronal reconnection model was developed, and we include it here as a reference, although it is not part of the population tests of the previous Sections. The two sources also differ intrinsically: NGC~1068 is Compton-thick, so its intrinsic X-ray luminosity, which sets both the magnetic field strength and the photon compactness of the corona (\Cref{sec:model}), is considerably more uncertain than that of the Compton-thin NGC~4151.
	
	We build, for each $\sigma_p$, the distribution of the expected spectral values with a two-dimensional kernel density estimate (KDE), using all realizations in which the simulated source was recovered (\Cref{sec:tsmaps}). Then, we compare it with the best fit to the unblinded data. Each realization is weighted by its TS, so that realizations yielding a more significant, and hence better-constrained, best-fit values contribute more to the density. Since the likelihood fit is restricted to $\hat{n}_s \in [0, 100]$ and $\hat{\gamma} \in [1, 4]$, and a fraction of the realizations lie at these bounds, we use a boundary-reflected KDE \citep{jones_simple_1993} to keep the density within the allowed parameter range.
	
	\begin{figure*}[ht]
		\centering
		\includegraphics[width=\linewidth]{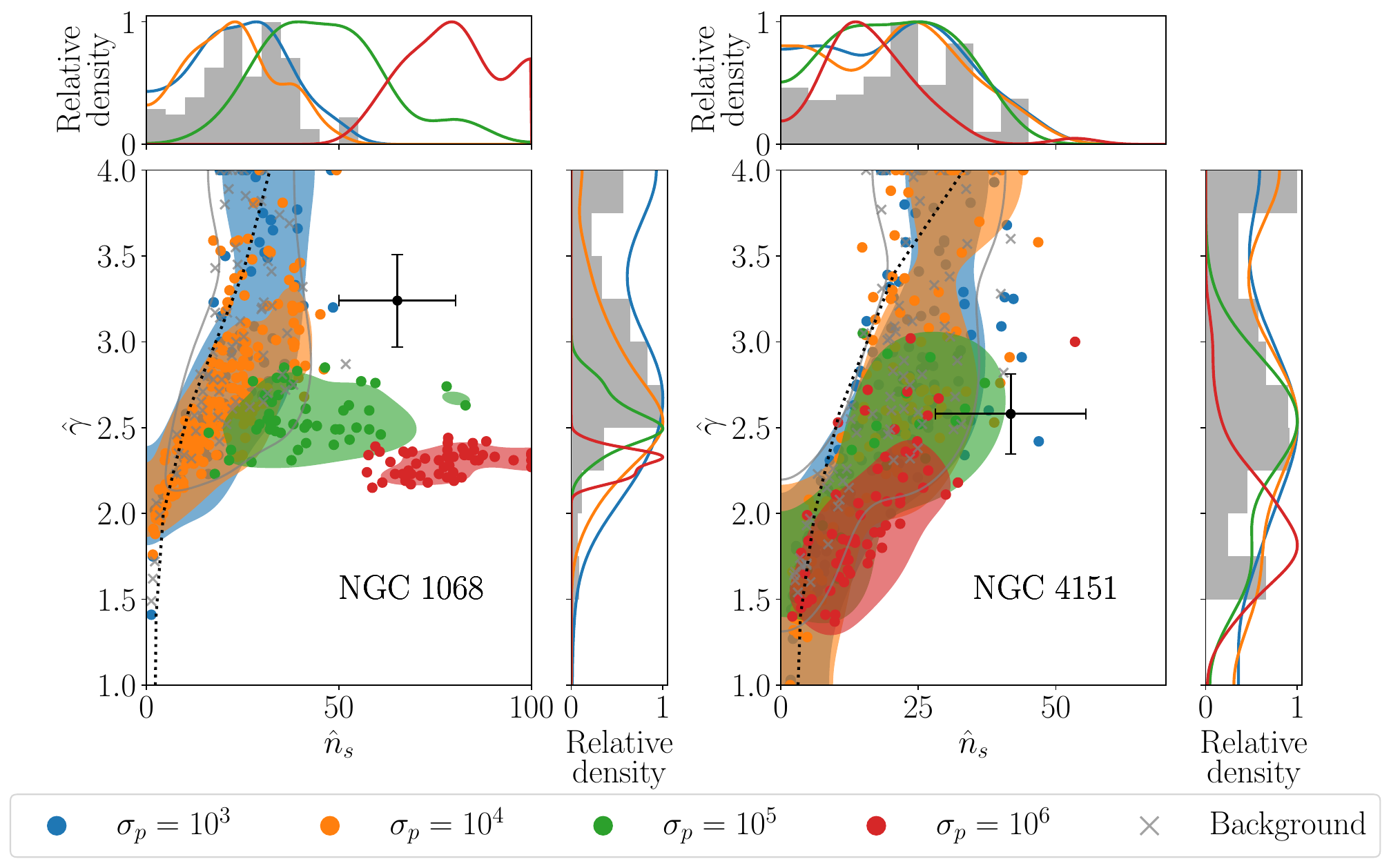}
		\caption{Best-fit parameters $(\hat{n}_s, \hat{\gamma})$ of the simulated realizations of \ngc{} (\textit{left}) and NGC~4151 (\textit{right}) in which the source is recovered (\Cref{sec:tsmaps}), for different $\sigma_p$ (colors). Filled regions show the 68\% HDR of the TS-weighted, boundary-reflected KDE, and the side panels the corresponding one-dimensional marginal densities. Grey crosses and the grey empty contours show background-only realizations. The black point marks the best fit to the unblinded data with its $1\sigma$ uncertainties, and the dotted line the number of signal events expected at the IceCube sensitivity flux as a function of the spectral index.}
		\label{fig:kde}
	\end{figure*}
	
	To quantify the agreement between the data and each scenario, we use highest-density regions (HDRs), i.e., the smallest regions of the $(\hat{n}_s, \hat{\gamma})$ plane that enclose a given fraction of the probability mass. For each $\sigma_p$, we determine the HDR whose boundary passes through the observed best fit and express its enclosed probability as a significance, using the two-sided Gaussian convention.
	
	\Cref{fig:kde}, left, shows the result for NGC~1068, whose best fit with \texttt{icecubepy} on the public 10-year data is $\hat{n}_s = 65.20\pm15.18$ and $\hat{\gamma} = 3.24\pm0.27$ (see \Cref{tab:unblinding}). The scenarios with $\sigma_p = 10^3$ and $10^4$ reproduce the soft spectrum but predict too few events, and the observed best fit lies beyond their $3.35\sigma$ and $4.63\sigma$ HDR contours, respectively. Conversely, $\sigma_p = 10^5$ and $10^6$ predict a comparable or larger number of events but a considerably harder spectrum, $\hat{\gamma} \approx 2.3$--$2.6$, and the observed best fit lies beyond $5\sigma$ from them. None of the four scenarios therefore reproduces both the number of events and the spectral shape observed for NGC~1068. For NGC~4151 (\Cref{fig:kde}, right), with best fit $\hat{n}_s = 41.8\pm13.7$ and $\hat{\gamma} = 2.58\pm0.23$, the observed best fit lies on the $1.51\sigma$, $1.63\sigma$, and $1.16\sigma$ HDR contours of $\sigma_p = 10^3$, $10^4$, and $10^5$, respectively, and beyond the 99.82\% ($3.12\sigma$) contour of $\sigma_p = 10^6$, so that the highest magnetization can be disfavored for this source.
	
	For \ngc{}, the comparison above uses the catalog values of \Cref{tab:sample}, i.e., $L_{2-10\mathrm{\,keV}} = 10^{42.93}$\,erg\,s$^{-1}$ and $M_\mathrm{BH} = 10^{6.93}\,M_\odot$. For a Compton-thick source such as \ngc{}, however, the intrinsic X-ray luminosity is difficult to recover from the observed spectrum, and broadband modeling including \textit{NuSTAR} data yields a considerably higher value, $L_{2-10\mathrm{\,keV}} = 7^{+7}_{-4}\times10^{43}$\,erg\,s$^{-1}$ \citep{marinucci_nustar_2015}. In addition, the model parameters that are not constrained by X-ray observations, i.e., $\eta_p$ and the proton spectral index $s_p$, were fixed to representative values (\Cref{sec:model}). Earlier applications of this model already indicated that a larger $\eta_p$ and/or $L_X$ would improve the agreement with the IceCube spectrum. \citet{fiorillo_tev_2024} adopted $\eta_p=0.1$, $L_X\simeq5\times10^{43}$ erg/s and $\sigma_p=10^{4.5}$, while \citet{karavola_neutrino_2025} used $\eta_p=1/3$ with a fainter corona and suggested that a brighter one with $\sigma_p\sim10^4$ would better match the data.
	
	We therefore repeated the comparison for \ngc{} alone, adopting $L_{2-10\mathrm{\,keV}} = 7\times10^{43}$\,erg\,s$^{-1}$ as the new baseline while keeping $M_\mathrm{BH}$ and $z$ fixed to the BASS DR2 values (\Cref{tab:sample}), with 500 realizations per scenario on a finer grid of magnetization values, and varying one ingredient at a time. In particular, we tested $L_{2-10\mathrm{\,keV}} = 10^{44}$\,erg\,s$^{-1}$, within the uncertainty of \citet{marinucci_nustar_2015}, and $2\times10^{44}$\,erg\,s$^{-1}$, above its upper bound and thus a very optimistic case, as well as $\eta_p = 0.3$, $s_p = 3.3$, and $s_X = \{1.7, 2.3\}$. We finally tested a proton population with $\eta_p = 0.3$ (as adopted in \citealt{karavola_neutrino_2025}) with an even steeper post-break spectrum ($s_p = 4$).  Spectra this steep are expected when reconnection proceeds with a very strong guide field \citep{comisso_concurrent_2024}. 
	
\begin{figure*}
		\centering
		\includegraphics[width=0.5\linewidth]{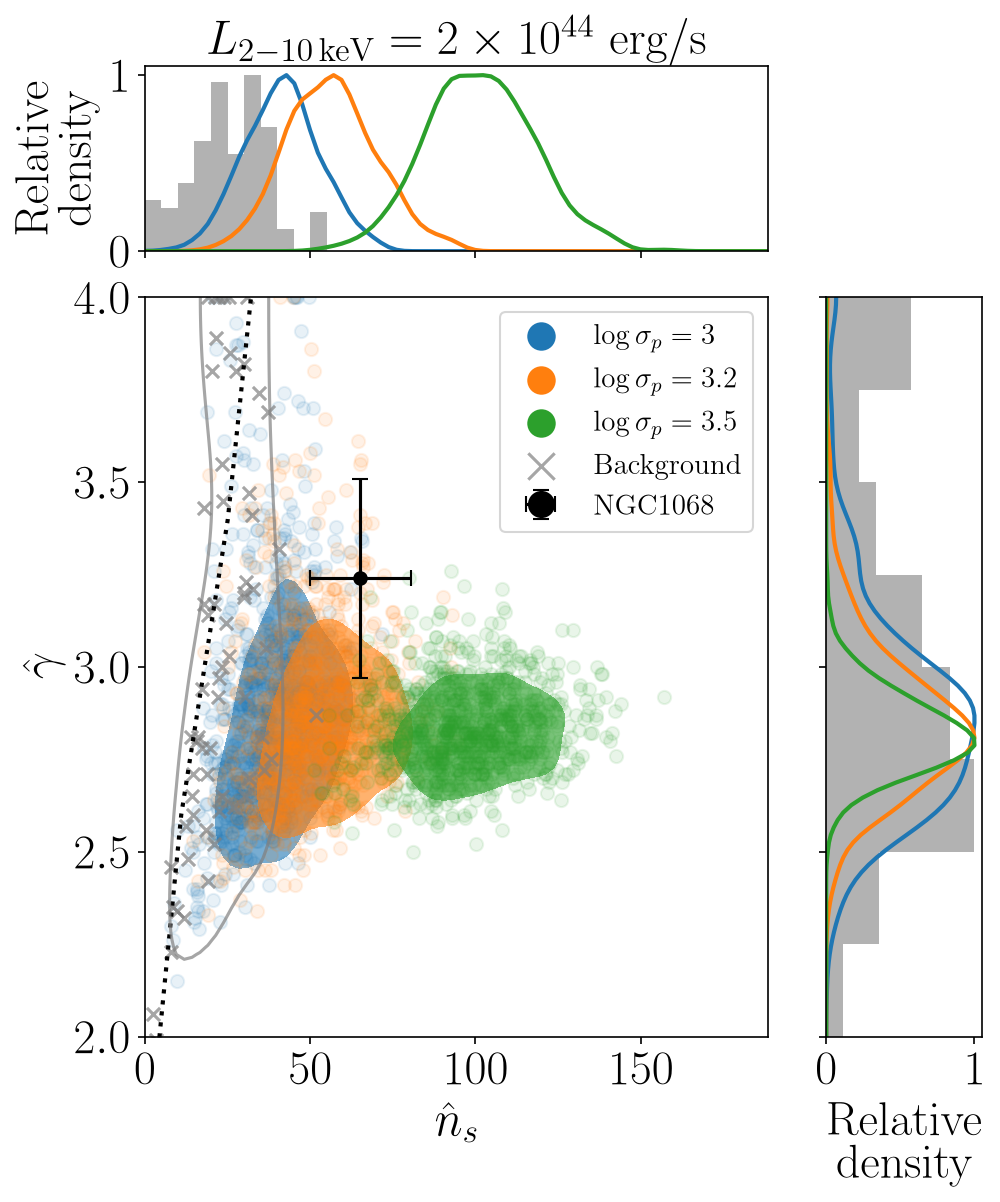}%
		\includegraphics[width=0.5\linewidth]{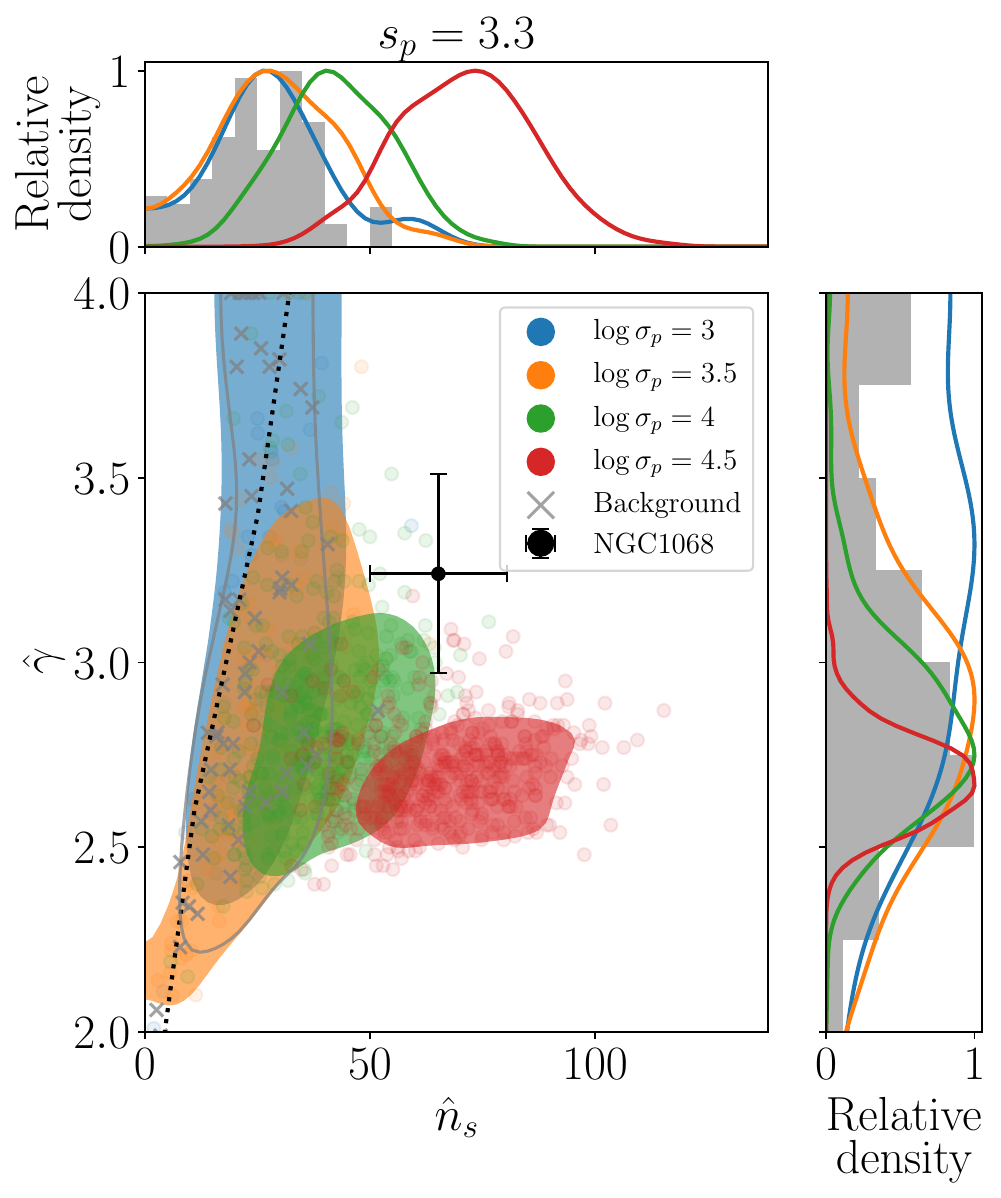} \\
		\includegraphics[width=0.5\linewidth]{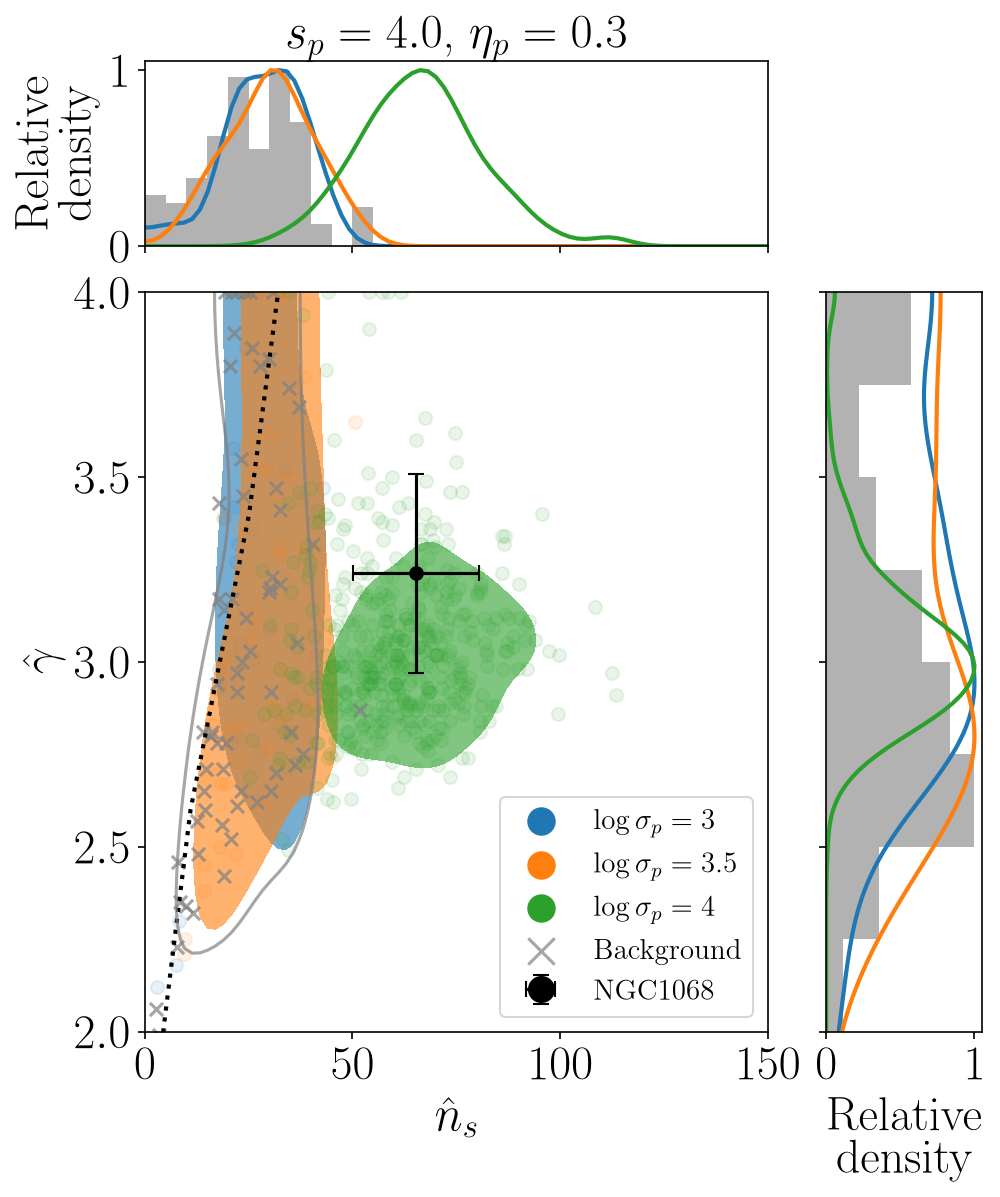}
		\caption{Same as \Cref{fig:kde} for \ngc{}, for alternative model parameters: $L_{2-10\mathrm{\,keV}} = 2\times10^{44}$ erg/s (\textit{left}), proton spectral index $s_p = 3.3$ (\textit{right}), and $s_p = 4.0$ with $\eta_p=0.3$ (\textit{bottom}). Colors indicate different $\sigma_p$. The black point marks the observed best fit with its $1\sigma$ uncertainties.}
		\label{fig:kde_variations}
	\end{figure*}

	When a single parameter is varied, the majority of the scenarios share that the realizations that yield as many events as observed for \ngc{} cluster at $\hat{\gamma} \approx [2.6 -3.0]$, while softer fitted indices occur only at low $\hat{n}_s$, where the fit is poorly constrained. These variations therefore mainly shift the predicted number of events, while the predicted spectrum remains somewhat harder than observed. A brighter corona is the most effective single change, since it increases both the injected proton power and the photon compactness, at fixed $\sigma_p$. For $L_{2-10\mathrm{\,keV}} =2\times10^{44}$ erg/s, i.e., the most optimistic case, the observed best fit lies on the $1.4\sigma$ HDR contour of $\sigma_p = 10^{3.2}$, and for $L_{2-10\mathrm{\,keV}} =10^{44}$ erg/s on the $1.8\sigma$ contour of $\sigma_p = 10^{3.5}$ (\Cref{fig:kde_variations}, left). Notably, a steeper proton spectrum, $s_p = 3.3$, has a similar effect, bringing the $\sigma_p = 10^4$ scenario to $1.9\sigma$, with the main difficulty of recovering the observed soft spectrum (\Cref{fig:kde_variations}, right). 
	
	The steep proton population with enhanced loading, $s_p = 4.0$ and $\eta_p = 0.3$, reproduces both the number of events and the spectral shape (\Cref{fig:kde_variations}, bottom). The steeper proton spectrum considerably softens the neutrino spectrum, and the larger $\eta_p$ compensates for the smaller number of protons at the highest energies. In particular, for $\sigma_p = 10^4$, the simulated realizations cluster around $\hat{n}_s \approx 65$ and $\hat{\gamma} \approx 3.0$, and the observed best fit lies on the $0.8\sigma$ HDR contour.
	
	Within the uncertainties on its intrinsic X-ray luminosity and on the proton population, the model can thus reproduce the neutrino signal of \ngc{} at the ${\lesssim}2\sigma$ level for $\sigma_p \leq 10^{4}$, i.e., in the same low-magnetization regime favored by the population analysis of \Cref{sec:counting}. This is consistent with the earlier indications that a larger $\eta_p$ and $L_X$ improve the agreement \citep{fiorillo_tev_2024, karavola_neutrino_2025}, although we find that the best agreement additionally requires a steep proton spectrum.
	
	\subsubsection{On the calorimetric assumption}
	\label{sec:calorimetry}
	The sample selection (\Cref{sec:sample}) is based on the maximum neutrino luminosity, $L_\nu^{\max}$, which is attained only if the coronal protons are calorimetric. Following \citet[][Eq.~3.7]{karavola_neutrino_2025}, this requires $\lambda_{X,\mathrm{Edd}} \geq \lambda_{\rm Edd,crit}(\sigma_p)$, where the critical Eddington ratio decreases with $\sigma_p$ ($\lambda_{\rm Edd,crit} \simeq 2.8$, $0.28$, and $0.028$ for $\sigma_p = 10^3$, $10^4$, and $10^5$) and saturates at $\lambda_{\rm Edd,crit} \simeq 2.8\times10^{-3}$ for $\sigma_p \gtrsim 10^6$. Each source therefore becomes calorimetric above a minimum magnetization, $\sigma_{p,\min}$, except for nine of the 82 sources, which lie below this floor and are not calorimetric for any $\sigma_p$. For the remaining sources, the median is $\log\sigma_{p,\min} = 5.2$; only 11 sources become calorimetric below $\sigma_p = 10^{4.5}$, and none below $10^{3.6}$.
	
	\begin{figure}
		\centering
		\includegraphics[width=\linewidth]{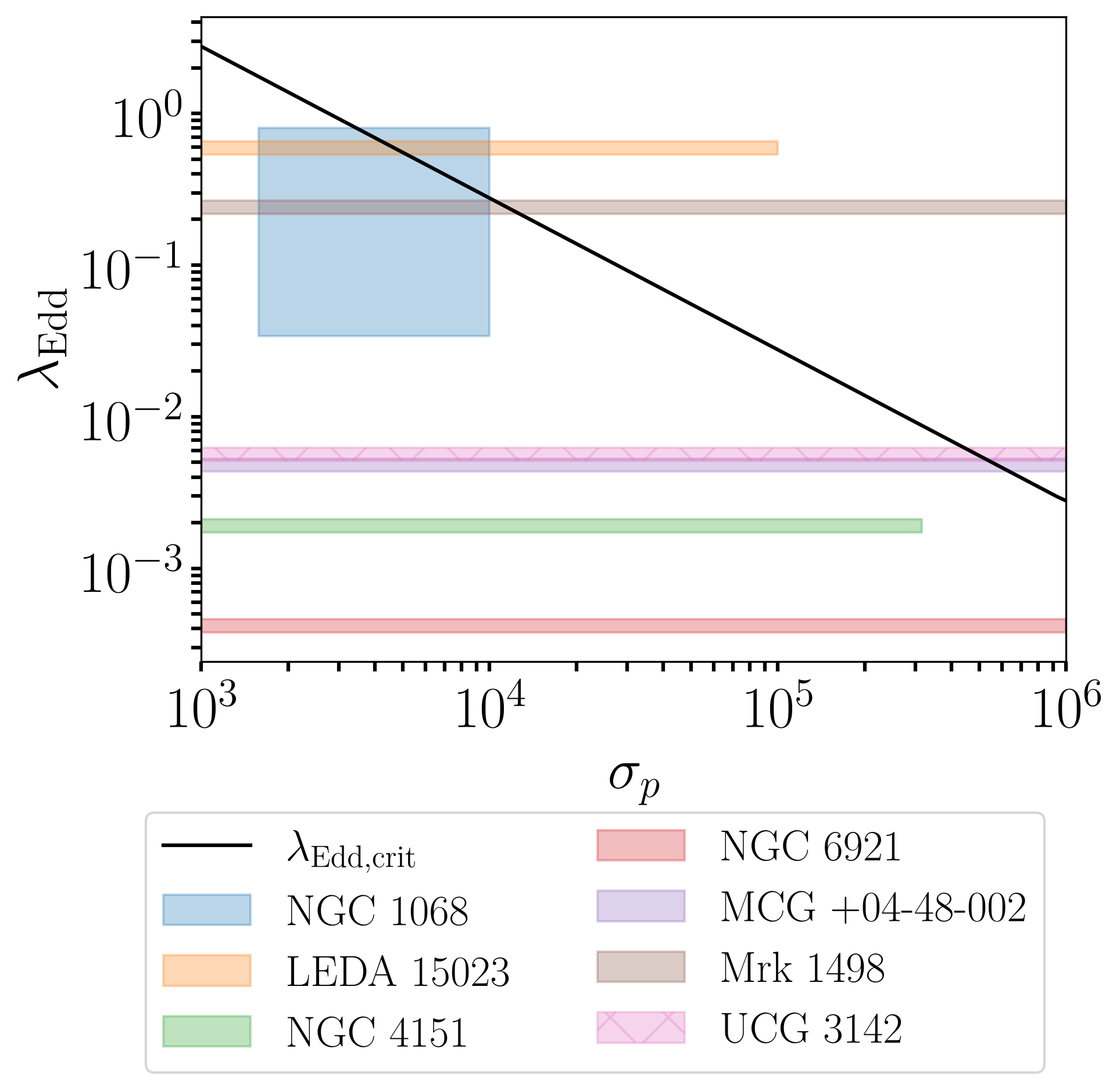}
		\caption{Eddington ratio of the recovered sources and NGC~1068 (shaded bands) over the range of $\sigma_p$ compatible with the unblinded data for each source. The black line corresponds to the critical Eddington ratio for calorimetry, $\lambda_{\rm Edd,crit}(\sigma_p)$ \citep[][Eq.~3.7]{karavola_neutrino_2025}. A source is calorimetric when its band lies above the line.}
		\label{fig:calorimetry}
	\end{figure}
	
	\Cref{fig:calorimetry} compares $\lambda_{X,\mathrm{Edd}}$ of the recovered sources, and of NGC~1068, with $\lambda_{\rm Edd,crit}$, over the range of $\sigma_p$ compatible with the unblinded data for each source. LEDA~15023 and Mrk~1498 become calorimetric at $\sigma_{p,\min} \approx 10^{3.7}$ and $10^{4.1}$, respectively. Although the data for Mrk~1498 do not allow us to discriminate between models, the simulations for LEDA~15023 do not exclude $\sigma_p \lesssim 10^4$, so we cannot exclude that this source is recovered with a magnetization at which it is calorimetric. In the case of NGC~1068, $\sigma_{p,\min}$ depends on the adopted $L_{2-10}$: $10^{4.9}$ for the catalog value, $10^{4.0}$ for $7\times10^{43}$~erg~s$^{-1}$ \citep{marinucci_nustar_2015}, and $10^{3.5}$ for $2\times10^{44}$~erg~s$^{-1}$. The favored range, $10^{3.2} \lesssim \sigma_p \lesssim 10^4$, lies close to the calorimetric threshold only for $L_{2-10} \gtrsim 7\times10^{43}$~erg~s$^{-1}$.
	
	The remaining recovered sources have low Eddington ratios. NGC~4151 ($\log\lambda_{X,\mathrm{Edd}} = -2.72$) and NGC~6921 ($-3.38$) lie below the floor, so they emit below $L_\nu^{\max}$ for every $\sigma_p$. For NGC~4151, a larger $\eta_p$, as tested for \ngc{}, would likely further disfavor the highest magnetizations, but move the source even farther from calorimetry. MCG~+04-48-002 ($-2.32$) and UGC~3142 ($-2.25$) become calorimetric only for $\sigma_p \gtrsim 10^{5.7}$, a range that the data cannot constrain for these sources. It is therefore not possible to establish whether these sources are recovered in a configuration in which they are calorimetric.
	
	In summary, the calorimetric fraction of the sample depends strongly on $\sigma_p$. None of the 82 sources is calorimetric at $\sigma_p = 10^3$, only five sources (${\sim}6\%$) for $\sigma_p \lesssim 10^{4.1}$, and 35\% and $\sim90$\% at $\sigma_p = 10^5$ and $10^6$, respectively. Combined with the upper limits on $f_\sigma$ (\Cref{sec:counting}), at most ${\sim}2$ sources are expected to be calorimetric at $\sigma_p \sim 10^4$ ($f_4 \lesssim 37\%$), consistent with the recovery of LEDA~15023 and Mrk~1498, two of these five sources. At high magnetization, at most ${\sim}4$ and ${\sim}7$ calorimetric sources are expected at $\sigma_p = 10^5$ and $10^6$ ($f_5 \lesssim 15\%$, $f_6 \lesssim 9\%$), a group that UGC~3142 and MCG~+04-48-002 would join only for $\sigma_p \gtrsim 10^{5.7}$. In the low-$\sigma_p$ regime favored by the population analysis, most sources therefore emit below $L_\nu^{\max}$, which may contribute to the small number of recoveries. Calorimetry is, however, not required for recovery given our definition. While \ngc{} is recovered close to the calorimetric limit for its favored $\sigma_p$, NGC~4151 is never calorimetric, so that its neutrino flux remains well below $F_{\nu_\mu}^{\max}$ even at $\sigma_p = 10^5$, the highest magnetization which cannot be disfavored with its data. 
	
	\section{Conclusion}
	\label{sec:conclusion}
	In this work, we tested the magnetic reconnection coronal model of \citet{karavola_neutrino_2025} using the IceCube 10-year public muon-track data for a sample of 82 Seyfert galaxies from BASS DR2. Rather than extrapolating from \ngc{} under a standard-candle assumption, we selected the $\approx20\%$ brightest X-ray sources assuming calorimetric conditions in the source, in a model independent way, and predicted the neutrino spectrum of each source from its intrinsic X-ray luminosity, black hole mass, and redshift. We then convolved these spectra with the public IceCube IRFs through \texttt{icecubepy}, scanning the unconstrained proton magnetization over $\sigma_p = 10^3$--$10^6$.
	
	Five sources lie within a TS cluster, the most significant being NGC~4151, at $3.8\sigma$ local significance, followed by LEDA~15023 at $2.9\sigma$. Three of them, NGC~4151, NGC~6921/MCG~+04-48-002, and Mrk~1498, are also among the sources driving the excess reported by \ICEvidence{}, and our sample contains 9 of the 11 sources responsible for that excess. None of these excesses is statistically significant, either individually or collectively. The binomial test reaches its minimum for NGC~4151 alone, with $1.5\sigma$ after correcting for trials, and finds no excess among the remaining sources once NGC~4151 is excluded. Sources reported by other searches but not recovered here, such as NGC~7469, CGCG~420-015, and Cygnus~A, are included in our sample, and their absence reflects mainly the different data sets and our definition of recovery.
	
	The number of sources recovered in the data provides the strongest constraint on the model. If all sources shared $\sigma_p = 10^5$ or $10^6$, we would expect to recover many more sources than the five observed. The more conservative values, $\sigma_p = 10^3$ and $10^4$, remain compatible with the data ($\mathrm{CL_s} = 0.303$ and $0.135$). Allowing for a mixture of magnetizations, the data are best described by all sources having $\sigma_p = 10^3$, and at most ${\sim}15\%$ and ${\sim}9\%$ of the sources can have $\sigma_p = 10^5$ and $10^6$, respectively ($2\sigma$). These limits are compatible with the scenario of \citet{karavola_diffuse_2026}, in which only ${\sim}10\%$ of non-jetted AGN coronae need high magnetizations for the population to account for the diffuse neutrino flux up to ${\sim}1$~PeV. This is also consistent with the calorimetric assumption. At low $\sigma_p$, most sources are not calorimetric and emit below $L_\nu^{\max}$, while at high $\sigma_p$ most of the sample is calorimetric but only a small fraction of sources is expected; in both regimes, few recoveries are therefore expected.
	
	For the two best-studied sources, consistent results are found when comparing the best-fit spectral parameters with the simulations. For NGC~4151, the highest magnetization, $\sigma_p = 10^6$, is disfavored at $\sim3\sigma$, while lower values are compatible within $2\sigma$. For \ngc{}, the fiducial model cannot reproduce both the number of events and the soft spectrum observed: while low magnetization predicts too few events, high magnetization shows too hard a spectrum, so that the observed best fit lies beyond $3\sigma$ for all $\sigma_p$. This tension is largely relieved in two ways. First, a brighter corona, as allowed by the uncertain intrinsic X-ray luminosity of this Compton-thick source, reproduces the observations below the $2\sigma$ level for $\sigma_p \sim 10^{3.2}$--$10^{3.5}$ with $L_{2-10\mathrm{\,keV}}\sim10^{44}$ erg/s. However, the predicted spectra remain somewhat harder than observed. Second, a steep proton spectrum, combined with a larger fraction of the Poynting luminosity transferred to non-thermal protons, relaxes the tension the most. With the value of $s_p=4.0$ and $\eta_p = 0.3$,  both the number of events and the soft spectrum recovered from \ngc{} are reproduced with $\sigma_p = 10^4$, within $1\sigma$. The neutrino spectrum of \ngc{} therefore probes not only the magnetization of the corona but also the shape of its non-thermal proton distribution. 
	
	Overall, our results show that, within the reconnection model, the high-magnetization regime cannot be common among X-ray-bright Seyfert galaxies, and that the low-magnetization regime, favored by the population, is also the one that can account for \ngc{}. The candidates identified here provide well-defined targets for future, more sensitive searches with IceCube-Gen2 \citep{aartsen_icecubegen2_2021}, Baikal-GVD \citep{allakhverdyan_diffuse_2023}  and P-ONE \citep{agostini_pacific_2020}. Applying the same selection to the Southern sky yields a comparable number of candidates, including the brightest X-ray Seyferts in BASS, such as Circinus and NGC~4945, which are natural targets for KM3NeT/ARCA \citep{adrian-martinez_letter_2016} and a global network of neutrino telescopes \citep{saurenhaus_detectability_2026}. 
	The same approach can be applied to other coronal models and future data releases for both X-ray and neutrino data.
	
	\begin{acknowledgements}
		JMSZ thanks Lea Marcotulli and Margot Boughelilba, for the helpful discussions throughout the development of this project. This work was supported by the European Research Council, ERC Starting Grant MessMapp, S.B. Principal Investigator, under contract no. 949555. The authors acknowledge Massimiliano Lincetto for the support and feedback on the neutrino data analysis with \texttt{icecubepy}. 
	\end{acknowledgements}
	
	\bibliographystyle{aa}
	\bibliography{references}
	
	\begin{appendix}
		\onecolumn
		\section{List of sources in sample}
		\label{app:sample}
		\begingroup
		\renewcommand{\longtab}[2][]{#2}
		\longtab[1]{
\begin{longtable}{llcccccc} 
\caption{Seyfert galaxies in the sample selected from the BASS survey, plus NGC~1068 and MCG~+04-48-002. Coordinates are in the J2000 equatorial frame. Redshifts are from the BASS DR2 catalog \citep{koss_bass_2022}, as are black hole masses except for three sources taken from the literature (see table notes); the mass estimation method is indicated by the superscript on $\log M_{\rm BH}$. Intrinsic $2$--$10$~keV luminosities ($L_{2-10\mathrm{\,keV}}$) are from \citet{ricci_bat_2017}. The last column is the X-ray Eddington ratio $\lambda_{\rm Edd}^{2-10}=L_{2-10}/L_{\rm Edd}$.}
\label{tab:sample} \\
\hline\hline
Source & BASS ID & $\alpha$ & $\delta$ & $z$ & $\log M_{\rm BH}$ & $\log L_{2-10\mathrm{\,keV}}$ & $\log\lambda_{\rm Edd}^{2-10}$ \\
 & SWIFT & [deg] & [deg] & & [$M_\odot$] & [erg\,s$^{-1}$] & \\
\hline
\endfirsthead
\caption{continued.}\\
\hline\hline
Source & BASS ID & $\alpha$ & $\delta$ & $z$ & $\log M_{\rm BH}$ & $\log L_{2-10\mathrm{\,keV}}$ & $\log\lambda_{\rm Edd}^{2-10}$ \\
 & SWIFT & [deg] & [deg] & & [$M_\odot$] & [erg\,s$^{-1}$] & \\
\hline
\endhead
\hline
\endfoot
\hline
\endlastfoot
NGC1068 & J0242.6+0000 & 40.670 & -0.013 & 0.0035 & 6.93\tablefootmark{d} & 42.93 & $-$2.10 \\
\hline
LEDA136991 & J0025.8+6818 & 6.387 & 68.362 & 0.0125 & 7.68\tablefootmark{a} & 43.14 & $-$2.64 \\
Mrk1148 & J0051.9+1724 & 12.978 & 17.433 & 0.0640 & 7.75\tablefootmark{b} & 44.12 & $-$1.73 \\
3C33 & J0109.0+1320 & 17.220 & 13.337 & 0.0594 & 8.83\tablefootmark{a} & 44.15 & $-$2.78 \\
MCG+8-3-18 & J0122.8+5003 & 20.643 & 50.055 & 0.0206 & 7.54\tablefootmark{a} & 43.98 & $-$1.66 \\
LEDA138501 & J0209.7+5226 & 32.406 & 52.444 & 0.0497 & 8.01\tablefootmark{b} & 43.96 & $-$2.15 \\
Mrk1040 & J0228.1+3118 & 37.060 & 31.312 & 0.0163 & 7.41\tablefootmark{b} & 43.41 & $-$2.10 \\
Q0241+622 & J0244.8+6227 & 41.240 & 62.468 & 0.0447 & 8.10\tablefootmark{e} & 44.04 & $-$2.16 \\
LEDA89928 & J0249.1+2627 & 42.247 & 26.511 & 0.0586 & 8.69\tablefootmark{a} & 44.10 & $-$2.69 \\
NGC1106 & J0250.7+4142 & 42.669 & 41.672 & 0.0144 & 8.33\tablefootmark{a} & 42.80 & $-$3.63 \\
LEDA166445 & J0251.3+5441 & 42.678 & 54.705 & 0.0153 & 7.44\tablefootmark{a} & 43.02 & $-$2.52 \\
NGC1142 & J0255.2-0011 & 43.801 & -0.184 & 0.0287 & 8.96\tablefootmark{a} & 43.70 & $-$3.36 \\
NGC1194 & J0304.1-0108 & 45.955 & -1.104 & 0.0136 & 7.83\tablefootmark{d} & 43.69 & $-$2.24 \\
3C111 & J0418.3+3800 & 64.589 & 38.027 & 0.0497 & 8.45\tablefootmark{b} & 44.53 & $-$2.02 \\
\textbf{LEDA15023} & \textbf{J0423.5+0414} & \textbf{65.920} & \textbf{4.134} & \textbf{0.0464} & \textbf{6.58\tablefootmark{a}} & \textbf{43.82} & \textbf{$-$0.86} \\
\textbf{UGC3142} & \textbf{J0443.9+2856} & \textbf{70.945} & \textbf{28.972} & \textbf{0.0218} & \textbf{8.07\tablefootmark{a}} & \textbf{43.29} & \textbf{$-$2.88} \\
LEDA86269 & J0444.1+2813 & 71.038 & 28.217 & 0.0105 & 7.98\tablefootmark{a} & 42.67 & $-$3.41 \\
UGC3157 & J0446.4+1828 & 71.624 & 18.461 & 0.0157 & 8.26\tablefootmark{a} & 42.85 & $-$3.51 \\
MCG-1-13-25 & J0451.4-0346 & 72.923 & -3.809 & 0.0155 & 7.20\tablefootmark{b} & 42.84 & $-$2.46 \\
LEDA168563 & J0452.2+4933 & 73.021 & 49.546 & 0.0283 & 7.88\tablefootmark{b} & 43.68 & $-$2.30 \\
Z420-15 & J0453.4+0404 & 73.357 & 4.062 & 0.0296 & 8.60\tablefootmark{a} & 44.00 & $-$2.70 \\
LEDA97068 & J0503.0+2302 & 75.743 & 22.998 & 0.0582 & 8.35\tablefootmark{b} & 43.98 & $-$2.47 \\
IRAS05078+1626 & J0510.7+1629 & 77.690 & 16.499 & 0.0174 & 6.88\tablefootmark{d} & 43.52 & $-$1.46 \\
Ark120 & J0516.2-0009 & 79.048 & -0.150 & 0.0326 & 8.07\tablefootmark{d} & 43.80 & $-$2.37 \\
UGC3374 & J0554.8+4625 & 88.723 & 46.439 & 0.0202 & 6.61\tablefootmark{d} & 43.79 & $-$0.92 \\
IRAS05589+2828 & J0602.2+2829 & 90.544 & 28.472 & 0.0331 & 8.00\tablefootmark{b} & 43.68 & $-$2.42 \\
Mrk3 & J0615.8+7101 & 93.901 & 71.037 & 0.0138 & 8.96\tablefootmark{a} & 43.67 & $-$3.39 \\
Mrk6 & J0651.9+7426 & 103.051 & 74.427 & 0.0190 & 8.10\tablefootmark{d} & 43.09 & $-$3.11 \\
UGC3752 & J0714.2+3518 & 108.516 & 35.279 & 0.0158 & 7.65\tablefootmark{a} & 43.07 & $-$2.68 \\
Z147-20 & J0725.8+3000 & 111.406 & 29.954 & 0.0179 & 7.75\tablefootmark{a} & 43.29 & $-$2.56 \\
Mrk78 & J0743.0+6513 & 115.674 & 65.177 & 0.0373 & 8.53\tablefootmark{a} & 43.82 & $-$2.81 \\
Mrk1210 & J0804.2+0507 & 121.024 & 5.114 & 0.0136 & 6.86\tablefootmark{a} & 43.13 & $-$1.83 \\
Mrk622 & J0807.9+3859 & 121.921 & 39.004 & 0.0231 & 7.54\tablefootmark{a} & 43.26 & $-$2.38 \\
Z121-75 & J0923.7+2255 & 140.929 & 22.909 & 0.0331 & 7.27\tablefootmark{b} & 43.45 & $-$1.92 \\
Mrk110 & J0925.0+5218 & 141.304 & 52.286 & 0.0352 & 7.29\tablefootmark{d} & 43.99 & $-$1.40 \\
UGC5101 & J0935.9+6120 & 143.965 & 61.353 & 0.0393 & 8.19\tablefootmark{a} & 44.23 & $-$2.06 \\
NGC3227 & J1023.5+1952 & 155.877 & 19.865 & 0.0033 & 6.77\tablefootmark{d} & 42.10 & $-$2.77 \\
SDSSJ103315.71+525217.8 & J1033.8+5257 & 158.316 & 52.872 & 0.1404 & 8.12\tablefootmark{f} & 44.33 & $-$1.89 \\
Mrk417 & J1049.4+2258 & 162.379 & 22.964 & 0.0327 & 8.06\tablefootmark{a} & 43.73 & $-$2.43 \\
NGC3516 & J1106.5+7234 & 166.698 & 72.569 & 0.0087 & 7.39\tablefootmark{d} & 42.72 & $-$2.77 \\
2MASXJ11140245+2023140 & J1114.3+2020 & 168.510 & 20.387 & 0.0271 & 8.07\tablefootmark{g} & 43.26 & $-$2.91 \\
NGC4051 & J1203.0+4433 & 180.790 & 44.531 & 0.0020 & 6.13\tablefootmark{d} & 41.33 & $-$2.90 \\
NGC4102 & J1206.2+5243 & 181.596 & 52.711 & 0.0024 & 7.84\tablefootmark{a} & 41.66 & $-$4.28 \\
\textbf{NGC4151} & \textbf{J1210.5+3924} & \textbf{182.636} & \textbf{39.406} & \textbf{0.0032} & \textbf{7.56\tablefootmark{d}} & \textbf{42.31} & \textbf{$-$3.35} \\
NGC4253 & J1218.5+2952 & 184.611 & 29.813 & 0.0129 & 6.82\tablefootmark{d} & 42.71 & $-$2.21 \\
NGC4388 & J1225.8+1240 & 186.445 & 12.662 & 0.0083 & 6.94\tablefootmark{d} & 43.05 & $-$1.99 \\
NGC4395 & J1202.5+3332 & 186.454 & 33.547 & 0.0011 & 5.45\tablefootmark{d} & 40.50 & $-$3.05 \\
NGC4500 & J1231.4+5758 & 187.842 & 57.965 & 0.0104 & 7.73\tablefootmark{a} & 42.75 & $-$3.08 \\
MCG+9-21-96 & J1303.8+5345 & 195.998 & 53.792 & 0.0301 & 7.67\tablefootmark{b} & 43.73 & $-$2.04 \\
Mrk248 & J1315.8+4420 & 198.822 & 44.407 & 0.0355 & 8.62\tablefootmark{a} & 43.57 & $-$3.15 \\
LEDA46599 & J1321.2+0859 & 200.248 & 8.978 & 0.0326 & 8.40\tablefootmark{a} & 43.49 & $-$3.01 \\
Mrk279 & J1352.8+6917 & 208.264 & 69.308 & 0.0302 & 7.43\tablefootmark{d} & 43.41 & $-$2.12 \\
NGC5506 & J1413.2-0312 & 213.312 & -3.208 & 0.0060 & 7.24\tablefootmark{a} & 42.99 & $-$2.35 \\
NGC5548 & J1417.9+2507 & 214.498 & 25.137 & 0.0167 & 7.72\tablefootmark{d} & 43.14 & $-$2.68 \\
Mrk817 & J1436.4+5846 & 219.092 & 58.794 & 0.0312 & 7.59\tablefootmark{d} & 43.49 & $-$2.20 \\
Z164-19 & J1445.6+2702 & 221.404 & 27.035 & 0.0297 & 7.22\tablefootmark{a} & 44.57 & $-$0.75 \\
Mrk841 & J1504.2+1025 & 226.005 & 10.438 & 0.0366 & 8.16\tablefootmark{b} & 43.67 & $-$2.59 \\
\textbf{Mrk1498} & \textbf{J1628.1+5145} & \textbf{247.017} & \textbf{51.775} & \textbf{0.0558} & \textbf{7.19\tablefootmark{c}} & \textbf{44.04} & \textbf{$-$1.25} \\
IRAS16288+3929 & J1630.5+3925 & 247.636 & 39.384 & 0.0304 & 7.89\tablefootmark{a} & 43.42 & $-$2.57 \\
NGC6232 & J1643.2+7036 & 250.834 & 70.632 & 0.0149 & 7.35\tablefootmark{a} & 42.82 & $-$2.63 \\
NGC6240N & J1652.9+0223 & 253.245 & 2.401 & 0.0247 & 8.83\tablefootmark{a} & 44.75 & $-$2.18 \\
NGC6552 & J1800.3+6637 & 270.030 & 66.615 & 0.0268 & 8.51\tablefootmark{a} & 43.27 & $-$3.34 \\
Q1821+643 & J1822.0+6421 & 275.489 & 64.343 & 0.2968 & 9.23\tablefootmark{b} & 45.77 & $-$1.56 \\
3C382 & J1835.0+3240 & 278.764 & 32.696 & 0.0579 & 8.01\tablefootmark{d} & 44.60 & $-$1.51 \\
3C390.3 & J1842.0+7945 & 280.538 & 79.771 & 0.0556 & 8.64\tablefootmark{d} & 44.52 & $-$2.22 \\
SSTSL2J185600.55+153758.4 & J1856.1+1539 & 284.002 & 15.632 & 0.0844 & 8.86\tablefootmark{b} & 44.32 & $-$2.64 \\
2MASSJ19334715+3254259 & J1933.9+3258 & 293.447 & 32.907 & 0.0587 & 8.30\tablefootmark{b} & 44.09 & $-$2.31 \\
3C403 & J1952.4+0237 & 298.066 & 2.507 & 0.0584 & 8.83\tablefootmark{a} & 44.08 & $-$2.85 \\
CygnusA & J1959.4+4044 & 299.868 & 40.734 & 0.0565 & 9.43\tablefootmark{d} & 44.37 & $-$3.16 \\
2MASXJ20145928+2523010 & J2015.2+2526 & 303.747 & 25.384 & 0.0459 & 7.36\tablefootmark{a} & 44.58 & $-$0.88 \\
Z373-11 & J2027.1-0220 & 306.733 & -2.277 & 0.0292 & 7.42\tablefootmark{a} & 43.48 & $-$2.04 \\
\textbf{NGC6921} & \textbf{J2028.5+2543D1} & \textbf{307.120} & \textbf{25.723} & \textbf{0.0141} & \textbf{8.72\tablefootmark{a}} & \textbf{42.81} & \textbf{$-$4.01} \\
MCG+04-48-002\tablefootmark{h} & J2028.5+2543D2 & 307.146 & 25.733 & 0.0133 & 7.98\tablefootmark{a} & 43.13 & $-$2.95 \\
4C+21.55 & J2033.4+2147 & 308.384 & 21.773 & 0.1736 & 8.85\tablefootmark{b} & 45.09 & $-$1.86 \\
4C+74.26 & J2042.3+7507 & 310.655 & 75.134 & 0.1050 & 9.83\tablefootmark{b} & 44.87 & $-$3.06 \\
4C+50.55 & J2124.6+5057 & 321.164 & 50.974 & 0.0154 & 7.97\tablefootmark{c} & 43.69 & $-$2.38 \\
IGRJ21277+5656 & J2127.4+5654 & 321.939 & 56.943 & 0.0149 & 7.15\tablefootmark{b} & 43.09 & $-$2.16 \\
UGC11910 & J2207.3+1013 & 331.758 & 10.233 & 0.0266 & 8.15\tablefootmark{a} & 44.41 & $-$1.84 \\
3C445 & J2223.9-0207 & 335.957 & -2.103 & 0.0561 & 7.89\tablefootmark{b} & 44.32 & $-$1.67 \\
NGC7319 & J2235.9+3358 & 339.015 & 33.976 & 0.0226 & 8.10\tablefootmark{a} & 43.14 & $-$3.06 \\
NGC7469 & J2303.3+0852 & 345.815 & 8.874 & 0.0160 & 6.96\tablefootmark{d} & 43.19 & $-$1.87 \\
NGC7603 & J2318.9+0013 & 349.736 & 0.244 & 0.0287 & 8.59\tablefootmark{b} & 43.65 & $-$3.04 \\
NGC7682 & J2328.9+0328 & 352.266 & 3.533 & 0.0171 & 7.84\tablefootmark{a} & 43.50 & $-$2.44 \\
UGC12741 & J2341.8+3033 & 355.481 & 30.582 & 0.0180 & 7.62\tablefootmark{a} & 42.94 & $-$2.78 \\
\end{longtable}
\tablefoot{Black hole mass estimation method: \tablefootmark{a}~stellar velocity dispersion ($\sigma_\star$); \tablefootmark{b}~broad H$\beta$ line; \tablefootmark{c}~broad H$\alpha$ line; \tablefootmark{d}~literature value compiled in BASS DR2; \tablefootmark{e}~\citet{phillipson_investigating_2023}; \tablefootmark{f}~\citet{marchesi_compton-thick_2019}; \tablefootmark{g}~\citet{akylas_black_2022}; \tablefootmark{h}~second counterpart of the BAT source J2028.5+2543 (component D2).}
}
		\endgroup
	\end{appendix}
\end{document}